\RequirePackage{fix-cm}

\documentclass[twocolumn,epjc3]{svjour3}  
\smartqed  % flush right qed marks, e.g. at end of proof
\RequirePackage{graphicx}
\usepackage{amssymb}
\usepackage{upgreek}
\usepackage[english]{babel} 
\usepackage{xcolor}
\usepackage{ulem}
\usepackage{dcolumn}   % needed for some tables
\usepackage{bm}        % for math
\usepackage{amsbsy}   % for math
\usepackage{multirow}
\usepackage{diagbox}
\usepackage{mathtools}
\usepackage[varvw]{newtxmath}
\usepackage{nicefrac}
\usepackage{comment}
\usepackage[T1]{fontenc}
\usepackage[utf8]{inputenc}
\usepackage{amsmath,amssymb}
\usepackage{booktabs}
\usepackage{enumitem}
\usepackage{tikz}
\usetikzlibrary{decorations.pathmorphing,arrows.meta,decorations.markings,shapes.misc,decorations.pathreplacing}
\tikzset{->-/.style={decoration={markings,mark=at position #1 with {\arrow{Stealth}}},postaction={decorate}}}

\usepackage[most]{tcolorbox}
\usepackage[colorlinks=true,linkcolor=blue!50!black,citecolor=blue!50!black,urlcolor=blue!50!black]{hyperref}

\journalname{Eur. Phys. J. C}
\begin{document}

\title{Superheavy Dark Matter Decaying through Clockwork-Suppressed Portal}
\subtitle{Probing ``$\nu$-Nightmare Dark Matter'' with KM3-230213A?}


\author{Olivier Deligny\thanksref{e1,addr1}}

\thankstext{e1}{e-mail:deligny@ijclab.in2p3.fr}


\institute{Laboratoire de Physique des 2 Infinis Ir\`ene Joliot-Curie (IJCLab)
CNRS/IN2P3, Universit\'{e} Paris-Saclay, Orsay, France \label{addr1}}

\date{Received: date / Accepted: date}

\maketitle

\begin{abstract}
We present a model of superheavy dark matter in which the feeble coupling responsible for its lifetime emerges from the clockwork mechanism. The dark matter particle is a fermion $\chi$ of mass $M_\chi\sim10^9$~GeV, identified with the chiral mode of a clockwork chain that is exponentially localised at one end, the mass being generated by a Majorana term at that end, whereas the decay products are located at the opposite end. Its effective coupling is consequently suppressed exponentially with the length of the chain, starting from fundamental parameters of order one. A $Z_2$ symmetry, the locality of the interactions and an approximate lepton-number symmetry forbid the faster decay channels, and no hierarchy problem is generated for the Higgs mass. The dominant decay channel produces a right-handed neutrino and a light pseudo-Goldstone scalar, with no Standard Model particles in the final state, and hence no electroweak or QCD cascade and no gamma ray. Active neutrinos appear only through the oscillation of the pseudo-Dirac right-handed neutrinos over cosmological distances. The model therefore provides a testable framework for a neutrino-only, extragalactic and isotropic signal with a cut-off at $E=M_\chi/2$. We derive the constraints from the Pierre Auger Observatory and IceCube in the lifetime--mass plane, $\tau_\chi\gtrsim10^{20}$~yr, and we apply the framework to the ultra-high-energy event KM3-230213A. The flux inferred from this single event is in tension with these limits, by a factor ranging from about two to a few tens depending on the matching procedure and on the parameter choices. 
\end{abstract}

%%%%%%%%%%%%%%%%%%%%%%%%%%%%%%%%%%%%%%%%%%%%%%%%%%%%%%%%%
\section{Introduction}
\label{sec:intro}
%%%%%%%%%%%%%%%%%%%%%%%%%%%%%%%%%%%%%%%%%%%%%%%%%%%%%%%%%

The nature and origin of dark matter (DM) remain among the central open questions in particle physics and cosmology. A particularly well-studied class of scenarios assumes that the DM particle was once in thermal equilibrium with the Standard Model (SM) plasma and subsequently departed from equilibrium through thermal freeze-out~\cite{Lee:1977ua}. Alternative production mechanisms have also attracted considerable attention, including gravitational particle production in the early Universe. In this case, DM is unavoidably generated through its coupling to the non-adiabatic changes of the gravitational background between the inflationary and reheating eras~\cite{Chung:1998zb,Kuzmin:1998kk,Chung:2001cb,Kolb:2023ydq}. For particles with mass $M_\chi\sim 10^9$\,GeV with feeble non-gravitational interactions with the SM sector, the population thus produced cannot be efficiently depleted by subsequent annihilations; the resulting relic abundance may exceed the observed one. By contrast, in a regime of low reheating temperature such that $T_{\rm RH}\ll M_\chi$, the gravitationally produced abundance is diluted by the entropy released at reheating; it scales with $T_{\rm RH}$ and is hence   strongly reduced. The risk of overproducing a DM particle of mass $M_\chi\sim 10^9$~GeV is then largely removed, and the observed abundance can be obtained or complemented by invoking a dedicated decay channel of the inflaton into the DM particle, with an adequate branching ratio~\cite{Garcia:2020wiy}.

The production of a superheavy particle, whether gravitational or through the decay of the inflaton, therefore provides an economical route to the generation of DM. Its meta-stability, however, poses a separate challenge. A scalar field $\phi$ that is neutral under the SM gauge group can generically couple to SM operators through interactions that are not forbidden by gauge invariance alone, such as $\phi(H^\dagger H)^n$, gauge-field strengths or curvature invariants, and such operators may require extremely small coefficients to ensure a lifetime much longer than the age of the Universe. The case of a fermion $\chi$ that is neutral under the SM gauge group is no more favourable. The leading operator is not even suppressed by a high scale: the renormalisable Yukawa interaction $\overline{L}\tilde{H}\chi$, which is allowed by gauge invariance and mixes $\chi$ with the active neutrinos, leads to decays into $\nu h$, $\nu Z$ and $\ell W$ at a rate $\Gamma\sim y^2 M_\chi/(16\pi)$. For $M_\chi\sim 10^9$~GeV, a lifetime in excess of $10^{23}$--$10^{24}$~yr~\cite{Ishiwata:2019aet,Alcantara:2019sco,Berat:2022iea,IceCube:2022clp,PierreAuger:2023vql,Deligny:2024fyx} thus requires $y\lesssim 10^{-31}$--$10^{-32}$. Further decay channels are provided at dimension six, by the dipole operator $\overline{\chi}\sigma^{\mu\nu}L\tilde{H}B_{\mu\nu}$, by the Higgs-dressed Yukawa interaction $\overline{L}\tilde{H}\chi\,(H^\dagger H)$ and by four-fermion operators such as $(\overline{\chi}L)(\overline{Q}d)$, all of which can remain relevant even when suppressed by the Planck scale. The challenge for a superheavy DM candidate is therefore twofold: one must account for the extreme suppression of the leading low-dimensional decay channels while simultaneously ensuring that higher-dimensional operators do not reintroduce faster decay channels. A further source of concern is the electroweak scale, since a superheavy state that couples to the Higgs doublet feeds back into the Higgs mass parameter through radiative corrections of order $M_\chi^2/(16\pi^2)$ times the square of the coupling involved.

In this work, we investigate a mechanism that addresses these difficulties without introducing a tiny coupling by hand. The SHDM particle is identified with the zero mode of a clockwork chain~\cite{Choi:2015fiu,Kaplan:2015fuy,Giudice:2016yja} of $n+1$ sites, exponentially localised at one end of the chain, the mass being generated by a Majorana term at that end. On the other hand, the SM fields, the right-handed neutrinos (RHNs) $N_I$ and a scalar $s$ are localised at the opposite end. Every interaction being local in the space of sites, the coupling of $\chi$ to the fields at the far end carries the amplitude of its zero mode at that site, $\varepsilon\simeq q^{-n}$, from which an exponentially small coupling emerges from order-one fundamental parameters for $q$ of order ten and a few tens of sites. The dominant decay channel is $\chi\to N s$, the RHN being the sole link between the SHDM sector and the SM. A $Z_2$ symmetry, under which $\chi$, its clockwork partners and $s$ are odd, forbids at all orders every operator involving a single $\chi$ and SM fields only, and, together with locality and an approximate lepton-number symmetry, keeps the remaining direct decays negligible. The same $Z_2$ symmetry forbids all renormalisable interactions between the SHDM sector and the Higgs doublet, and the scalar $s$ is a pseudo-Goldstone boson whose derivative couplings are protected by a shift symmetry, so that the construction does not introduce a hierarchy problem of its own.

This mechanism has a distinctive observational counterpart. In generic SHDM models, the decay into SM states initiates electroweak and hadronic cascades; the neutrino signal is then accompanied by a sizeable flux of gamma rays, which yields the most stringent constraints on the lifetime, and is dominated by decays in the Galactic halo, hence pointing towards the Galactic Centre. Here, the primary decay products do not fragment, and active neutrinos are produced only through the oscillation of the pseudo-Dirac RHN, the length of which, $L_{\rm osc}\simeq10$~Mpc, is much larger than the size of the Galactic halo. The Galactic contribution is thus suppressed by a factor $\lesssim10^{-5}$, and the only detectable neutrinos are of extragalactic origin, so that the signal is isotropic, without any excess towards the Galactic Centre and with a spectrum cut off at $E=M_\chi/2$. We refer to this situation as a concrete realisation of the ``$\nu$-nightmare'' scenario~\cite{Morrison:2022zwk}.

Such a signature is of particular interest in view of the ultra-high-energy neutrino event KM3-230213A recently reported by the KM3NeT Collaboration~\cite{KM3NeT:2025npi}, with an estimated energy of about 220~PeV. The arrival direction of the event does not point towards the Galactic Centre, which is consistent with an isotropic origin, and no gamma-ray signal at high energies is currently interpretable as the signature of the decay of a DM particle. We thus explore the model parameters needed to explain the event. The flux inferred from this single event is in tension with the limits on the diffuse neutrino flux from the Pierre Auger Observatory and IceCube, as noted by the KM3NeT Collaboration, and the model does not remove this tension by itself. We show, however, how the parameters of the model reduce it to a level that depends on how the single-event flux is matched to the model.

The paper is organised as follows. In Section~\ref{sec:clockwork}, we  review the clockwork mechanism, the portal and the lifetime. In Section~\ref{sec:model}, we  present the model, with the field content, the symmetries and the neutrino sector, and we discuss in Section~\ref{sec:SHDM_longevity}  the longevity of $\chi$. The Higgs hierarchy is addressed in Section~\ref{sec:higgs}. In Section~\ref{sec:constraints}, we compute the extragalactic neutrino flux and derive the constraints from the Pierre Auger and IceCube observatories in the lifetime--mass plane, and in Section~\ref{sec:epilogue}, we apply the framework to KM3-230213A. We conclude in Section~\ref{sec:conclusion}, and more technical material is given in the appendices.

%%%%%%%%%%%%%%%%%%%%%%%%%%%%%%%%%%%%%%%%%%%%%%%%%%%%%%%%%
\section{SHDM clockwork chain}
\label{sec:clockwork}
%%%%%%%%%%%%%%%%%%%%%%%%%%%%%%%%%%%%%%%%%%%%%%%%%%%%%%%%%

We review in this section how the clockwork mechanism~\cite{Choi:2015fiu,Kaplan:2015fuy,Giudice:2016yja} can naturally protect a superheavy fermion $\chi$ against rapid decay. The essential feature of the mechanism is that $\chi$ is identified with the light chiral mode of a chain of fermions, which is exponentially localised at one end of the chain. The mass of $\chi$ is generated by a Majorana term at that end of the chain, whereas its interactions with the fields responsible for its decay are localised at the opposite end. Consequently, an interaction that is of order unity at the fundamental level induces an exponentially small effective coupling between $\chi$ and the relevant final states, so that the small coupling responsible for the longevity of the superheavy state is not a fundamental parameter, but rather an emergent consequence of the localisation of the light mode in the space of sites.

\subsection{The clockwork sector}
\label{sec:clockwork_sector}

We consider a set of $n+1$ left-handed Weyl fermions $(\psi_0,\psi_1,\ldots,\psi_n)$ and $n$ Weyl fermions $(\xi_1,\xi_2,\ldots,\xi_n)$ carrying the opposite charge, so that Dirac-type mass terms linking the two sets are allowed. In the kinetic and mass sectors, the clockwork Lagrangian is
\begin{multline}
\label{eqn:L_CK}
\mathcal{L}_{\rm CK}
=
\mathrm{i}\sum_{j=0}^{n}\psi_j^\dagger\bar\sigma^\mu\partial_\mu\psi_j
+\mathrm{i}\sum_{j=1}^{n}\xi_j^\dagger\bar\sigma^\mu\partial_\mu\xi_j
\\
-
\left[
m\sum_{j=1}^{n}
\left(
\psi_{j-1}\xi_j-q\,\psi_j\xi_j
\right)
+\mathrm{h.c.}
\right].
\end{multline}
Here, $\bar\sigma^\mu=(1,-\vec\sigma)$ in the mostly-minus metric convention, with $\vec\sigma$ the Pauli matrices. All fermion fields are two-component left-handed Weyl spinors, and the spinor indices are contracted implicitly, $\psi\xi\equiv\psi^\alpha\xi_\alpha$. The parameter $m$ sets the overall mass scale of the clockwork sector, while the relative factor $q>1$ between the two nearest-neighbour mass terms is the defining ingredient of the construction, as it generates a hierarchical localisation of the light mode along the chain. In matrix notation, defining $\Psi^T=(\psi_0,\psi_1,\ldots,\psi_n)$ and $\Xi^T=(\xi_1,\ldots,\xi_n)$, the mass terms can be written as
\begin{equation}
\label{eqn:L_mass}
\mathcal{L}_{\rm mass}=-\,\Xi^T M_{\rm CK}\,\Psi+\mathrm{h.c.},
\end{equation}
with the mass matrix
\begin{equation}
\label{eqn:M_CK}
M_{\rm CK}=m
\begin{pmatrix}
1 & -q & 0 & \cdots & 0\\
0 & 1 & -q & \cdots & 0\\
0 & 0 & 1 & \ddots & 0\\
\vdots & \vdots & \ddots & \ddots & -q\\
0 & 0 & 0 & 1 & -q
\end{pmatrix}.
\end{equation}
The matrix has dimensions $n\times(n+1)$ and therefore possesses one exactly massless chiral mode. The corresponding null vector $v=(v_0,v_1,\ldots,v_n)^T$ of the mass matrix satisfies $M_{\rm CK}\,v=0$, which leads to the recursion relation $v_{j-1}=q\,v_j$. Therefore,
\begin{equation}
\label{eqn:vj}
v_j=\mathcal{N}_0\,q^{-j},
\end{equation}
with the normalisation factor
\begin{equation}
\label{eqn:N0}
\mathcal{N}_0^2=\left[\sum_{j=0}^{n}q^{-2j}\right]^{-1}=\frac{1-q^{-2}}{1-q^{-2(n+1)}}\simeq 1-q^{-2}.
\end{equation}
The canonically normalised zero-mode field, which will be identified with the DM particle $\chi$, is consequently
\begin{equation}
\label{eqn:zero_mode}
\chi=\sum_{j=0}^{n}v_j\,\psi_j=\mathcal{N}_0\sum_{j=0}^{n}q^{-j}\psi_j,
\end{equation}
so that $\psi_j\supset\mathcal{N}_0\,q^{-j}\chi$. For $q>1$, the zero mode is therefore localised towards the $\psi_0$ end of the chain, with a wave-function amplitude at site $j$ proportional to $q^{-j}$. In particular, its amplitude at the opposite end is
\begin{equation}
\label{eqn:zero_mode_endpoint}
\varepsilon\equiv v_n=\mathcal{N}_0\,q^{-n}\simeq\sqrt{1-q^{-2}}\,q^{-n}.
\end{equation}

The remaining $n$ fermionic states form massive Dirac fermions, conventionally referred to as the clockwork gears. Their masses are
\begin{equation}
\label{eqn:gear_masses}
m_k
=
m\sqrt{q^2+1-2q\cos\left(\frac{k\pi}{n+1}\right)},
\qquad
k=1,\ldots,n,
\end{equation}
the lightest of them being of the order of $m(q-1)$. Thus, the clockwork spectrum consists of one light chiral zero mode together with $n$ massive gears whose masses are set by the underlying scale $m$.

The zero mode acquires its mass $M_\chi$ from a Majorana mass term localised at the $\psi_0$ end of the chain, where its amplitude is maximal,
\begin{equation}
\label{eqn:L_M}
\mathcal{L}_{M}=-\frac{\mu}{2}\,\psi_0\psi_0+\mathrm{h.c.},
\qquad
M_\chi\simeq\mu\,\mathcal{N}_0^2\simeq\mu.
\end{equation}
For the gears to be heavier than the DM particle, so that they cannot provide an on-shell decay channel for $\chi$, the parameters of the chain are chosen such that $m(q-1)\gtrsim\sqrt{n}\,M_\chi$. This condition also ensures that the mixing between the zero mode and the gears induced by $\mu$, which is parametrically suppressed, only shifts the localisation exponent, as shown in~\ref{app:gears}.

\subsection{The clockwork portal}
\label{sec:clockwork_portal}

We now illustrate how the decay of $\chi$ is made possible; letting the exact setup details for Section~\ref{sec:model}. The SM fields are localised at the end of the chain, namely at the site $n$, and interact there only with $\psi_n$. We assume a $Z_2$ symmetry under which $\chi$ is odd as well as all gears whereas all the SM fields are even. A decay of $\chi$ into SM states alone is thus forbidden, which is precisely the purpose of the introduction of this symmetry. To allow for a decay without violating the $Z_2$ symmetry, we introduce at the same site two additional fields. The first one is a light real scalar $s$, odd under the $Z_2$ symmetry and singlet under the SM gauge group. The second one is a Weyl fermion $N$, singlet under the SM gauge group and even under the $Z_2$ symmetry, which is the right-handed neutrino (RHN) that also gives mass to one active neutrino through the Yukawa interaction $\overline{L}\tilde{H}N$. With these charges, the decay $\chi\to N s$ is the minimal channel compatible with the $Z_2$ symmetry. Since every interaction is local in the space of sites, only $\psi_n$ appears in the interaction with $N$ and $s$,
\begin{equation}
\label{eqn:L_portal}
\mathcal{L}_{\rm portal}=-\,y_\star\,s\,\psi_n N+\mathrm{h.c.},
\end{equation}
where $y_\star=\mathcal{O}(1)$ is here a dimensionless coupling (in the specific setup of Section~\ref{sec:model}, the precise Lorentz structure of this interaction will imply a reduced dimensionless coupling). The operator $s\,\psi_n\,LH$, which is also allowed by the gauge and $Z_2$ symmetries, is suppressed with respect to Eq.~\eqref{eqn:L_portal}, as also discussed in Section~\ref{sec:model}. Upon expressing $\psi_n$ in terms of the clockwork mass eigenstates, the interaction becomes
\begin{equation}
\label{eqn:Lportal_masseigenstate}
\mathcal{L}_{\rm portal}
=-\,y_\star\,\varepsilon\,s\,\chi N-y_\star\sum_{k=1}^{n}v_n^{(k)}\,s\,\psi^{(k)}N+\mathrm{h.c.}
\end{equation}
Consequently, the coupling to $\chi$ is suppressed by its amplitude at the end of the chain,
\begin{equation}
\label{eqn:yeff}
y_{\rm eff}
=
y_\star\,\varepsilon
=
y_\star\,\mathcal{N}_0\,q^{-n}
\simeq
y_\star\sqrt{1-q^{-2}}\,q^{-n}.
\end{equation}
By contrast, the couplings to the gears are not exponentially suppressed in general, because higher modes have a sizeable wave-function support on the end of the chain. Since $m_k>M_\chi$, they cannot provide an on-shell decay channel for $\chi$, and can be integrated out, so that the exponentially suppressed coupling of Eq.~\eqref{eqn:Lportal_masseigenstate} is the relevant interaction below the clockwork scale. For the two-body decay $\chi\to N s$, neglecting the final-state masses, the decay width is
\begin{equation}
\label{eqn:Gamma_CK}
\Gamma_\chi
\simeq
\frac{|y_{\rm eff}|^2}{16\pi}\,M_\chi
\propto q^{-2n},
\end{equation}
which corresponds to a lifetime
\begin{equation}
\label{eqn:tau_CK}
\tau_\chi\simeq 3.3\times10^{-32}\left(\frac{10^9~\mathrm{GeV}}{M_\chi}\right)\frac{q^{2n}}{y_\star^2}~\mathrm{s}.
\end{equation}
The lifetime of $\chi$ is consequently enhanced exponentially with the length of the chain.

%%%%%%%%%%%%%%%%%%%%%%%%%%%%%%%%%%%%%%%%%%%%%%%%%%%%%%%%%
\section{The model}
\label{sec:model}
%%%%%%%%%%%%%%%%%%%%%%%%%%%%%%%%%%%%%%%%%%%%%%%%%%%%%%%%%

We now embed the clockwork mechanism of Section~\ref{sec:clockwork} in a complete model, containing the SM fields, two
RHNs,\footnote{Two RHNs are minimally required to generate the masses of the active neutrinos through the type-I seesaw mechanism~\cite{Frampton:2002qc,Raidal:2002xf,Ibarra:2003up}.} a light pseudo-Goldstone scalar and a SHDM chain, and we list the symmetries that determine which decay channels of $\chi$ are open. The RHNs have a pseudo-Dirac structure, that is, a very small Majorana mass compared with their Dirac mass~\cite{Wolfenstein:1981kw,Petcov:1982ya,Beacom:2003eu}.

%%%%%%%%%%%%%%%%%%%%%%%%%%%%%%%%%%%%%%%%%%%%%%%%%%%%%%%%%
\subsection{Field content}
\label{sec:field_content}
%%%%%%%%%%%%%%%%%%%%%%%%%%%%%%%%%%%%%%%%%%%%%%%%%%%%%%%%%

The indices used in the following are $a=e,\upmu,\uptau$ for the lepton flavour, $I=1,2$ for the RHNs, $j=0,\ldots,n$ for the $n+1$ sites of the clockwork chain, and $k=1,\ldots,n$ for its $n$ mass eigenstates, referred to as the clockwork gears, the remaining mass eigenstate being the SHDM fermion $\chi$. The fields, their charges under the discrete symmetry $Z_2$ and under the global lepton number $U(1)_L$ introduced below, and their location in the space of sites are given in Table~\ref{tab:fields}.

\begin{table*}[th]
\centering
\begin{tabular}{lcccp{5.4cm}}
\toprule
Field & Spin & $Z_2$ & $U(1)_L$ & Location\\
\midrule
$L_a$, $H$, other SM fields & $\tfrac12,0$ & $+$ & $+1,\,0$ & site $n$\\
$N_I$ (RHN, left-handed Weyl) & $\tfrac12$ & $+$ & $-1$ & site $n$\\
$s$ (real, pseudo-Goldstone, $s=f\theta$) & $0$ & $-$ & $0$ & derivative couplings to site $n$\\
$\rho$ (radial mode, mass $\sim f$) & $0$ & $+$ & $0$ & decoupled below $f$\\
$\psi_j$, $j=0,\ldots,n$ & $\tfrac12$ & $-$ & $-1$ & clockwork chain\\
$\xi_j$, $j=1,\ldots,n$ & $\tfrac12$ & $-$ & $+1$ & clockwork chain \\
$\phi$ (inflaton) & $0$ & $+$ & $0$ & couples at site $0$\\
\bottomrule
\end{tabular}
\caption{Fields, charges and location.}
\label{tab:fields}
\end{table*}

Every operator of the model is localised at a single site of the chain. The SM fields and the RHNs sit at the site $n$, the inflaton couples at the site $0$, and the field $s$ couples to the chain only through the site $n$. No operator connects two different sites other than the clockwork mass terms themselves, so that the only way for the SHDM sector to reach the SM sector is through the amplitude of the zero mode at the end of the chain.

We assign to the fields the charges of a global $U(1)_L$ given in Table~\ref{tab:fields}, with $\psi_j$ and $N_I$ carrying the same charge. This symmetry is broken in exactly two places: by the Majorana mass $\mu$ of the SHDM and by the Majorana masses $M_{IJ}$ of the RHNs, since $\psi\psi$ and $NN$ carry charge $-2$. Both $\mu$ and $M_{IJ}$ are thus spurions of charge $+2$~\cite{Chivukula:1987py,DAmbrosio:2002vsn}. Since $U(1)_L$ is spurious, operators that violate it are not forbidden, but are suppressed by the corresponding powers of $\mu$ or $M_{IJ}$, in the sense of technical naturalness~\cite{tHooft:1979bh}. The same approximate lepton-number symmetry underlies the pseudo-Dirac structure of the RHNs considered in Section~\ref{sec:nu_sector}, as in inverse-seesaw~\cite{Wyler:1982dd,Mohapatra:1986bd} and related models~\cite{Shaposhnikov:2006nn,Kersten:2007vk,Gavela:2009cd}.

%%%%%%%%%%%%%%%%%%%%%%%%%%%%%%%%%%%%%%%%%%%%%%%%%%%%%%%%%
\subsection{The Lagrangian}
\label{sec:lagrangian}
%%%%%%%%%%%%%%%%%%%%%%%%%%%%%%%%%%%%%%%%%%%%%%%%%%%%%%%%%

The effective Lagrangian below the scale $f$ reads as
\begin{equation}
\mathcal{L}=\mathcal{L}_{\rm SM}+\mathcal{L}_N+\mathcal{L}_s+\mathcal{L}_{\rm CK}+\mathcal{L}_M+\mathcal{L}_{\rm portal}
+\mathcal{L}_\phi,
\label{eqn:L_total}
\end{equation}
where $\mathcal{L}_{\rm CK}$ and $\mathcal{L}_M$ are given by Eqs.~\eqref{eqn:L_CK} and~\eqref{eqn:L_M}, and the other contributions are detailed below. A Majorana term at site $j$ feeds the zero mode with the weight $q^{-2j}$, so that the site $0$ dominates and the others can be ignored.

\paragraph{Portal: the intended decay.} The only coupling of $s$ to the SHDM chain that is allowed by the $Z_2$ symmetry, $U(1)_L$ and the shift symmetry of Section~\ref{sec:s} is the derivative one,
\begin{equation}
\mathcal{L}_{\rm portal}=\sum_{I}\frac{c_I}{f}\,(\partial_\mu s)\,\big(\psi_n^\dagger\bar\sigma^\mu N_I\big)+\mathrm{h.c.},
\label{eqn:L_portal_deriv}
\end{equation}
where $f$ is the decay constant of the pseudo-Goldstone boson $s$, that is, the scale at which the global symmetry whose shift symmetry protects $s$ is spontaneously broken and which suppresses all its interactions. We consider a benchmark value of $f=10^{16}~\mathrm{GeV}$. Once expressed in terms of $\chi$, the operator leads to 
\begin{equation}
\mathcal{L}_{\rm portal}=\sum_I\frac{c_I\,\varepsilon}{f}\,(\partial_\mu s)\,\big(\chi^\dagger\bar\sigma^\mu N_I\big)+\mathrm{h.c.},
\label{eqn:L_portal_chi}
\end{equation}
where $\varepsilon=\mathcal{N}_0\,q^{-n}$ is the amplitude of the zero mode at site $n$ (Eq.~\eqref{eqn:zero_mode_endpoint}) and the two couplings $c_I$ are of order one. This operator is $Z_2$-even, neutral under $U(1)_L$, and local at the site $n$. For an on-shell decay $\chi\to N_I s$ with massless final states, the equation of motion turns the derivative into the mass of $\chi$, so that the process is equivalent to the Yukawa coupling of Eq.~\eqref{eqn:L_portal}, with
\begin{equation}
y_I\equiv y_\star\,\varepsilon=c_I\,\frac{M_\chi}{f}\,\varepsilon .
\label{eqn:y_I}
\end{equation}
In this setup, the generic coupling $y_\star$ of Section~\ref{sec:clockwork_portal} is thus not of order one, but of order $M_\chi/f\sim10^{-7}$ for $f=10^{16}~\mathrm{GeV}$. The two couplings $c_I$ determine the branching ratios into the two RHNs, ${\rm BR}_I=c_I^2/(c_1^2+c_2^2)$.

%%%%%%%%%%%%%%%%%%%%%%%%%%%%%%%%%%%%%%%%%%%%%%%%%%%%%%%%%
\subsection{Neutrino sector}
\label{sec:nu_sector}
%%%%%%%%%%%%%%%%%%%%%%%%%%%%%%%%%%%%%%%%%%%%%%%%%%%%%%%%%

In two-component notation, the Yukawa interaction $\overline{L}\tilde{H}N$ used above reads as $(L_aH)N_I$, so that
\begin{equation}
\mathcal{L}_N=\sum_I \mathrm{i}\,N_I^\dagger\bar\sigma^\mu\partial_\mu N_I-\Big[\tfrac12 M_{IJ}N_IN_J+Y_{aI}\,(L_aH)N_I\Big]+\mathrm{h.c.},
\label{eqn:L_N}
\end{equation}
with $Y$ a $3\times2$ matrix of Yukawa couplings and $M_{IJ}$ a symmetric matrix of tiny Majorana masses. After electroweak symmetry breaking, the mass matrix in the basis $(\nu_a,N_I)$ is
\begin{equation}
\mathcal{M}_\nu=\begin{pmatrix}0 & m_D\\ m_D^{T} & M_N\end{pmatrix},
\label{eqn:Mnu}
\end{equation}
where $m_D=Y\,v/\sqrt2$, $v=246~\mathrm{GeV}$ and $M_N$ denotes the matrix $M_{IJ}$. We work in the regime $M_N\ll m_D$. Since $m_D$ is a $3\times2$ matrix, it has rank two: one active neutrino remains massless, and each of the two other active combinations forms with one RHN a pseudo-Dirac pair, of Dirac mass $m_i$ equal to the corresponding mass measured in oscillations. For normal ordering, $m_2\simeq8.6~\mathrm{meV}$ and $m_3\simeq50~\mathrm{meV}$~\cite{Esteban:2024eli}, which corresponds to $Y_i\simeq\sqrt2\,m_i/v\simeq5\times10^{-14}$ and $3\times10^{-13}$. The smallness of $Y$ is not addressed in this work, as in all models with pseudo-Dirac neutrinos~\cite{Wolfenstein:1981kw,Petcov:1982ya,Beacom:2003eu}. For simplicity, we also neglect the off-diagonal entries of $M_N$ in the basis where $m_D$ is diagonal and write $M_N={\rm diag}(M_2,M_3)$.

For each pair $i$, the Majorana mass $M_i$ splits the two mass eigenstates of masses $m_i\pm M_i/2$, so that
\begin{equation}
\delta m_i^2=2\,m_i\,M_i .
\label{eqn:dm2}
\end{equation}
The state produced in the decay of $\chi$ is the pure sterile flavour $N_I$, that is, an equal-weight superposition of the two mass eigenstates of the pair. It oscillates into the active partner over the length
\begin{eqnarray}
L_{{\rm osc},i}&=&\frac{4\pi E}{\delta m_i^2}\nonumber \\
&\simeq&10\,\left(\frac{E}{5\times10^{8}~\mathrm{GeV}}\right)\left(\frac{4\times10^{-12}~\mathrm{eV}^2}{\delta m_i^2}\right)~\mathrm{Mpc},
\label{eqn:Losc}
\end{eqnarray}
and the probability to be detected as an active neutrino after a distance $L$ is
\begin{equation}
P_i(N\to\nu)=\sin^2\!\left(\frac{\pi L}{L_{{\rm osc},i}}\right).
\label{eqn:Posc}
\end{equation}
With $m_3=50~\mathrm{meV}$, the value $\delta m_3^2=4\times10^{-12}~\mathrm{eV}^2$ needs $M_3\simeq4\times10^{-11}~\mathrm{eV}$. Inside the Galactic halo, $L\lesssim10~\mathrm{kpc}\ll L_{\rm osc}$ so that $P\simeq(\pi L/L_{\rm osc})^2\lesssim10^{-5}$, whereas over cosmological distances the oscillation averages to $P\to1/2$. The distinctive experimental signature of the model follows from this oscillation pattern. The detectable neutrinos are of extragalactic origin, in contrast to most SHDM models, in which the indirect signal is dominated by the decays in the Galactic halo. As a consequence, the expected signal is isotropic, instead of the anisotropy typical of the DM distribution in the halo, which would point towards the Galactic centre. The flavour content of the active partner of the pair $i$ is given by $|U_{ai}|^2$, as measured in oscillation experiments. 

The smallness of $M_N$ is stable against radiative corrections, as shown in~\ref{app:radiative}.

%%%%%%%%%%%%%%%%%%%%%%%%%%%%%%%%%%%%%%%%%%%%%%%%%%%%%%%%%
\subsection{The pseudo-Goldstone scalar $s$}
\label{sec:s}
%%%%%%%%%%%%%%%%%%%%%%%%%%%%%%%%%%%%%%%%%%%%%%%%%%%%%%%%% 

The decay $\chi\to N_I s$ requires a scalar $s$, which must be rather light so as not to reintroduce a hierarchy problem for the Higgs mass. A heavy scalar $s$ would be allowed by the symmetries to couple to the Higgs doublet through $\lambda_{sH}\,s^2|H|^2$, which would induce $\delta m_H^2\sim\lambda_{sH}\,m_s^2/16\pi^2$ and thus introduce a hierarchy problem, unless $\lambda_{sH}$ is tuned to extremely small values. Keeping $s$ light avoids this contribution altogether, since its effect on the Higgs mass is then of the order of $\lambda_{sH}\,m_s^2/16\pi^2\ll m_H^2$.

A scalar coupling with strength $\lambda$ to fermions of mass $m_g\sim5\times10^{9}~\mathrm{GeV}$ receives radiative corrections $\delta m_s\sim\lambda\,m_g/2\pi$~\cite{tHooft:1979bh,Vissani:1997ys}. Keeping $s$ at $\sim10~\mathrm{GeV}$ would therefore require either $\lambda\lesssim10^{-8}$ or a fine-tuning. The natural way out is to take $s$ to be a pseudo-Goldstone boson, as for the axion~\cite{Peccei:1977hh,Weinberg:1977ma,Wilczek:1977pj} and axion-like particles~\cite{Jaeckel:2010ni,Marsh:2015xka,Choi:2020rgn}, the lightness of which is then protected by a symmetry rather than tuned. To this end, let $\varphi=\frac{1}{\sqrt2}(f+\rho)\,e^{\mathrm{i}s/f}$ be a complex scalar charged under a global $U(1)_S$, which is spontaneously broken at the scale $f$. The field $s=f\theta$ is the corresponding Goldstone boson, the symmetry acting as the shift $s\to s+\alpha f$, and the $Z_2$ symmetry acts as $\varphi\to\varphi^*$, which maps $s\to-s$ and leaves the radial mode $\rho$ even. At energy scales below the mass of $\rho$, the effective Lagrangian is
\begin{equation}
\mathcal{L}_s=\tfrac12(\partial_\mu s)(\partial^\mu s)-V(s)+\frac{c_H}{f^2}(\partial_\mu s)(\partial^\mu s)\,|H|^2,
\label{eqn:L_s}
\end{equation}
with
\begin{equation}
V(s)=m_s^2f^2\left(1-\cos\frac{s}{f}\right)\simeq\tfrac12 m_s^2s^2
\label{eqn:V_s}
\end{equation}
the only source of explicit breaking of the shift symmetry~\cite{Freese:1990rb}. Since the portal involves only $\partial_\mu s$~\cite{Georgi:1986df,Chikashige:1980ui}, the invariance under the shift protects the mass of $s$ against the heavy gears, and the couplings of $s$ to the SM are suppressed by $1/f^2$~\cite{Bauer:2017ris} (see~\ref{app:s}). Global symmetries are expected to be violated by gravity~\cite{Kallosh:1995hi}, which could generate additional contributions to $V(s)$ suppressed by powers of the reduced Planck mass $\bar M_{\rm Pl}$; these are assumed here to be absorbed in $m_s$.

The value $m_s=10~\mathrm{GeV}$ is a benchmark rather than a requirement: the kinematics of the decay only needs $m_s\ll M_\chi$, and any such value gives the same line at $E=M_\chi/2$. The shift symmetry makes the mass of $s$ technically natural, the potential of Eq.~\eqref{eqn:V_s} being its only source of explicit breaking. The value is chosen heavy enough compared with the reheating temperature to prevent any thermal production of $s$. For the couplings of Eq.~\eqref{eqn:L_s}, the production rate through the operator $(\partial s)^2|H|^2/f^2$ is of order $\Gamma\sim T^5/f^4$, to be compared with the expansion rate $\mathcal{H}\sim T^2/\bar M_{\rm Pl}$, that is $\Gamma/\mathcal{H}\sim T^3\bar M_{\rm Pl}/f^4$. This ratio is largely negligible for $f\gtrsim10^{16}~\mathrm{GeV}$ and $T\lesssim T_{\rm RH}$ (this is an upper estimate, since the Higgs boson is not part of the plasma at these temperatures), so that $s$ never reaches thermal equilibrium. We nevertheless take $T_{\rm RH}\lesssim m_s/10$ as a safety margin; any residual production through unforeseen interactions is then Boltzmann suppressed by a factor of order $\mathrm{e}^{-m_s/T_{\rm RH}}\lesssim\mathrm{e}^{-10}$. Its production in the late decay of $\chi$, which has converted a fraction of the DM of order $t_0/\tau_\chi\lesssim10^{-10}$ by today, is negligible with respect to radiation and to DM. In this way, no dark radiation is generated. A population of $s$ may in addition result from the initial misalignment of the field, which is discussed in~\ref{app:cosmo}.

%%%%%%%%%%%%%%%%%%%%%%%%%%%%%%%%%%%%%%%%%%%%%%%%%%%%%%%%%
\subsection{Inflaton sector and cosmology}
\label{sec:inflaton}
%%%%%%%%%%%%%%%%%%%%%%%%%%%%%%%%%%%%%%%%%%%%%%%%%%%%%%%%%

\begin{table*}[!t]
\centering
\begin{tabular}{p{7cm}p{9cm}}
\toprule
Forbidden or suppressed operator & Reason\\
\midrule
$(L_aH)\psi_j$, $\psi_j\sigma^{\mu\nu}(L_aH)B_{\mu\nu}$, $(L_aH)\psi_j(H^\dagger H)$, four-fermion operators with a single $\psi_j$ & $Z_2$ (odd number of odd fields), at every site and at all orders\\
$s\,(L_aH)N_I$, $s\,N_IN_J$, $s$, $s^3$ & $Z_2$\\
$s\,\psi_n\psi_n$, $s^2\psi_nN_I$ & $Z_2$\\
$s\,\psi_nN_I$, $s\,\xi_nN_I$, $s^2|H|^2$, $\mathcal{R}\,s^2$ & shift symmetry (non-derivative couplings of $s$)\\
$(\partial_\mu s)\,\xi_n^\dagger\bar\sigma^\mu N_I$ & $U(1)_L$ (charge $-2$): needs a spurion\\
$\dfrac{1}{f\Lambda}(\partial_\mu s)(L_aH)\sigma^\mu\psi_n^\dagger$ & $Z_2$-even and shift-invariant, but $\Delta L=2$: needs the spurion $\mu$\\
$\dfrac{1}{f\Lambda^2}(\partial_\mu s)(L_aH)\sigma^{\mu\nu}\partial_\nu\psi_n$ & $Z_2$-even and $\Delta L=0$, but of dimension seven\\
$\chi\to s\,LH$ through a virtual $N_I$ & portal coupling times the neutrino Yukawa $Y\sim10^{-13}$, $\Gamma/\Gamma(\chi\to N_Is)\sim Y^2/16\pi^2\sim10^{-27}$\\
\bottomrule
\end{tabular}
\caption{Operators forbidden or suppressed by the symmetries of the model.}
\label{tab:forbidden}
\end{table*}

The inflaton $\phi$, a $Z_2$-even singlet with $M_\phi>2M_\chi$, decays to the SHDM through an interaction at the site $0$, where the zero mode is not suppressed,
\begin{equation}
\mathcal{L}_\phi=-\tfrac12\,y_\phi\,\phi\,\psi_0\psi_0+\mathrm{h.c.}=-\tfrac12\,y_\phi\,\mathcal{N}_0^2\,\phi\,\chi\chi+\mathrm{h.c.}
\label{eqn:L_phi}
\end{equation}
In the low reheating-temperature regime adopted in this work, the SHDM abundance is fixed by a dedicated decay channel of the inflaton, $\phi\to\chi\chi$~\cite{Giudice:2000ex,Garcia:2020wiy,Heurtier:2019beu}, where $\phi$ is the inflaton of mass $M_\phi$, and the branching ratio of this channel, $B$, is a free parameter of the model. The inflaton decays mostly at the reheating temperature $T_{\rm RH}$~\cite{Kofman:1997yn,Allahverdi:2010xz}, at which the energy density of the radiation produced equals that of the oscillating inflaton. Since each decay of the inflaton contributes with two $\chi$ particles, the number of $\chi$ per unit of entropy at reheating is, with the number density of inflatons $n_\phi=\rho_\phi/M_\phi$ and the entropy density $\mathsf{s}=(2\pi^2/45)\,g_{\star \mathsf{s}}T_{\rm RH}^3$ (with $g_{\star \mathsf{s}}$ the relativistic number of degrees of freedom at reheating)~\cite{Mambrini:2021cwd},
\begin{equation}
Y_\chi\equiv\frac{n_\chi}{\mathsf{s}}=\frac32\,B\,\frac{T_{\rm RH}}{M_\phi},
\end{equation}
where $n_\chi$ is the number density of $\chi$, and $Y_\chi$ is conserved after reheating since the lifetime of $\chi$ is much longer than the age of the Universe. The present relic abundance is obtained from the entropy density today~\cite{Kolb:1990vq,Mambrini:2021cwd}, so that, with $\Omega_\chi$ the density parameter of $\chi$ and $h$ the reduced Hubble constant,
\begin{equation}
\Omega_\chi h^2\simeq2.74\times10^{8}\,\frac{M_\chi}{\mathrm{1\,GeV}}\,Y_\chi=0.12 ,
\end{equation}
the last equality expressing that $\chi$ accounts for the whole DM~\cite{Planck:2018vyg}. For $M_\chi=10^{9}~\mathrm{GeV}$, this requires $Y_\chi\simeq4\times10^{-19}$, and, for $M_\phi=3\times10^{13}~\mathrm{GeV}$ and $T_{\rm RH}=0.5~\mathrm{GeV}$, a branching ratio $B\simeq2\times10^{-5}$. By contrast, the irreducible gravitational production of $\chi$ is of the order of $Y_{\rm grav}\sim M_\chi T_{\rm RH}/\bar M_{\rm Pl}^2\sim10^{-28}$~\cite{Mambrini:2021zpp,Clery:2021bwz,Clery:2022wib,Barman:2022qgt}, which is far below the target $Y_\chi\simeq4\times10^{-19}$. 

Other cosmological checks, in particular the initial value of $s$, are given in~\ref{app:cosmo}.

%%%%%%%%%%%%%%%%%%%%%%%%%%%%%%%%%%%%%%%%%%%%%%%%%%%%%%%%%
\section{SHDM longevity}
\label{sec:SHDM_longevity}
%%%%%%%%%%%%%%%%%%%%%%%%%%%%%%%%%%%%%%%%%%%%%%%%%%%%%%%%%

\begin{figure}[t]
\centering
\begin{minipage}[b]{0.5\columnwidth}
\centering
\begin{tikzpicture}[scale=0.9, every node/.style={font=\small}]
  \draw[->-=0.35, thick] (-2,0) node[left] {$\chi$} -- (0,0);
  \node[cross out, draw, thick, minimum size=6pt, inner sep=0pt] at (-1,0) {};
  \node[above=3pt] at (-1,0) {$\mu$};
  \draw[->-=0.6, thick] (0,0) -- (1.8,1.0) node[right] {$\nu_a$};
  \draw[dashed, thick]  (0,0) -- (1.8,-1.0) node[right] {$s$};
  \draw[dashed, thick]  (0,0) -- (0,1.2);
  \node[cross out, draw, thick, minimum size=6pt, inner sep=0pt] at (0,1.2) {};
  \node[above=3pt] at (0,1.2) {$\langle H\rangle$};
  \fill (0,0) circle (2.5pt);
  \node[below=5pt] at (0.,-0.2) {$c'\varepsilon/f\Lambda$};
\end{tikzpicture}
\end{minipage}
\caption{Decay $\chi\to\nu_as$ through the dimension-six operator $(\partial_\mu s)(L_aH)\sigma^\mu\psi_n^\dagger/(f\Lambda)$ once the Higgs doublet takes its vacuum expectation value. This operator violates lepton number by two units, so that it requires an insertion of the spurion $\mu$, and is further suppressed by $v/\Lambda$, which gives $y_{\rm direct}/y_I\sim v\mu/\Lambda^2$.}
\label{fig:direct}
\end{figure}
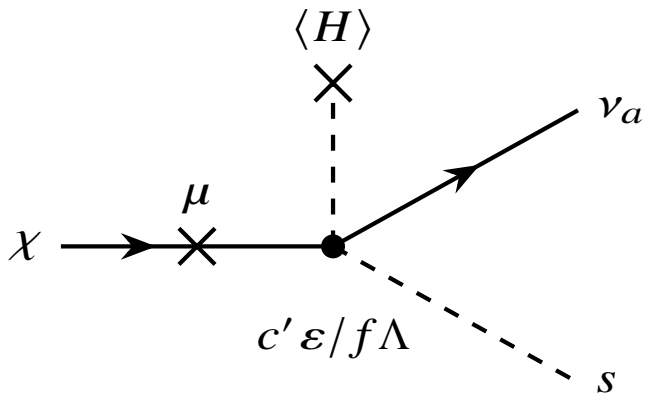

Using Eq.~\eqref{eqn:y_I} for the effective coupling and Eq.~\eqref{eqn:Gamma_CK} for the width, the lifetime of $\chi$ through $\chi\to N_Is$ is
\begin{equation}
\tau_\chi\simeq3.3\times10^{-32}\left(\frac{10^9~\mathrm{GeV}}{M_\chi}\right)\left(\frac{f}{M_\chi}\right)^{2}\frac{q^{2n}}{c^2\,\mathcal{N}_0^2}~\mathrm{s},
\label{eqn:tau_f}
\end{equation}
where $c^2=c_1^2+c_2^2$ and $\mathcal{N}_0^2\simeq1-q^{-2}$. This expression neglects the factor $\mathrm{e}^{-2n\delta}$ that results from the mixing of $\psi_0$ with the gears, of order $1/4$ for $n=22$ and $m(q-1)=5M_\chi$ (\ref{app:gears}), which is absorbed in the coefficient $c$ at the level of an $\mathcal{O}(1)$ factor. For $q=10$, each additional site of the chain allows for increasing the lifetime by a factor 100. For instance, for $n=22$, $f=10^{16}~\mathrm{GeV}$, $M_\chi=10^9~\mathrm{GeV}$ and $c=1$, one gets $\tau_\chi\approx10^{19}~\mathrm{yr}$. As announced, the lifetime is thus controlled by the integer $n$ and by order-one parameters, and there is no continuous parameter to be adjusted.

\begin{figure*}[!t]
\centering
\begin{tikzpicture}[scale=0.9, every node/.style={font=\small}]
% (a) N-L loop
\begin{scope}
 \draw[dashed] (-1.9,0) -- (-0.9,0) node[midway,above] {$H$};
 \draw[dashed] (0.9,0) -- (1.9,0) node[midway,above] {$H$};
 \draw[thick,->-=0.55] (-0.9,0) arc (180:0:0.9) ;
 \draw[thick] (-0.9,0) arc (180:360:0.9);
 \node at (0,1.25) {$L$}; \node at (0,-1.25) {$N$};
 \fill (-0.9,0) circle (1.6pt) node[below left] {$Y$};
 \fill (0.9,0) circle (1.6pt) node[below right] {$Y$};
 \node at (0,-2.2) {(a) loop of a RHN: $\propto Y^2M_N^2$};
\end{scope}
% (b) radial mode loop
\begin{scope}[xshift=6.4cm]
 \draw[dashed] (-1.9,-1) -- (0,-1) node[midway,above] {$H$};
 \draw[dashed] (0,-1) -- (1.9,-1) node[midway,above] {$H$};
 \draw[dashed,thick] (0,-0.3) circle (0.7);
 \fill (0,-1) circle (1.6pt) node[below] {$\lambda_{\varphi H}$};
 \node at (0,0.75) {$\rho$};
 \node at (0,-2.2) {(b) radial mode: $\propto\lambda_{\varphi H}m_\rho^2$};
\end{scope}
% (c) gravitational threshold
\begin{scope}[xshift=12.8cm]
 \draw[dashed] (-1.9,-1) -- (-0.5,-1) node[midway,above] {$H$};
 \draw[dashed] (0.5,-1) -- (1.9,-1) node[midway,above] {$H$};
 \draw[dashed] (-0.5,-1) -- (0.5,-1);
 \draw[decorate,decoration={snake,amplitude=1.2pt,segment length=6pt}] (0,-1) -- (0,-0.1);
 \node[right] at (0.05,-0.5) {$h_{\mu\nu}$};
 \draw[thick] (0,0.5) circle (0.6);
 \node at (0,0.5) {gears};
 \node at (0,-2.2) {(c) gears and gravity: $\propto m_g^4/\bar M_{\rm Pl}^2$};
\end{scope}
\end{tikzpicture}
\caption{Representative contributions to the Higgs mass from the SHDM sector: (a) the loop of a right-handed neutrino $N$ and a lepton doublet $L$ through the Yukawa coupling $Y$, (b) the loop of the radial mode $\rho$ through the portal $\lambda_{\varphi H}|\varphi|^2|H|^2$, and (c) a loop of heavy gears $g$ coupled to the Higgs line through a graviton $h_{\mu\nu}$. The direct coupling of the Higgs to $\chi$ or to a gear is forbidden by the $Z_2$ symmetry and is therefore absent.}
\label{fig:higgs_diagrams}
\end{figure*}
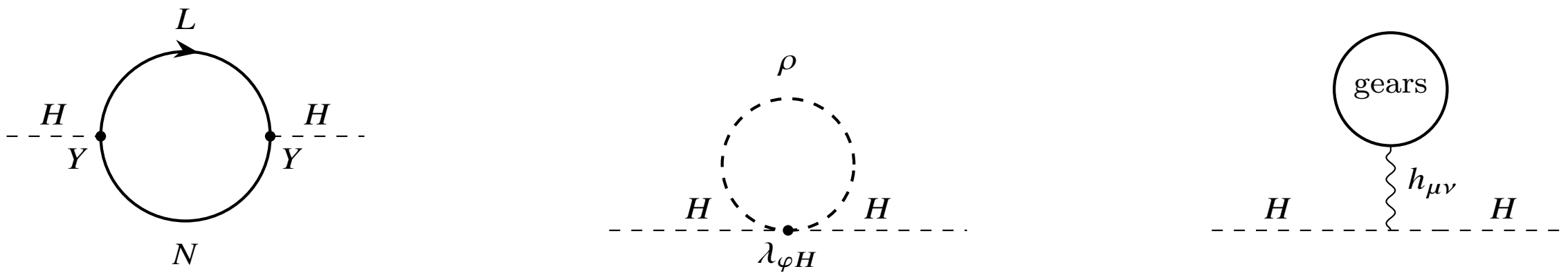

The operators that would induce a decay of $\chi$ other than $\chi\to N_Is$ are either forbidden by the symmetries of the model, or suppressed by a combination of the lepton-number spurion and a high scale $\Lambda$, taken to be the reduced Planck mass. The complete list is given in Table~\ref{tab:forbidden}. The symmetries act in a hierarchical manner. The $Z_2$ symmetry forbids, at all orders and at all sites, every operator with a single odd field and SM or RHN fields only, such as the Yukawa interaction, the dipole operator and the four-fermion operators discussed in the introduction. The operators that remain contain an odd number of $s$, and the shift symmetry forbids their non-derivative form. The derivative operators that couple $s$ to the SM fields are suppressed either by the lepton-number spurion or by their dimension. All of these operators are localised at the site $n$ and involve the field $\psi_n$, which contains the zero mode with the amplitude $\varepsilon$, $\psi_n\supset\varepsilon\,\chi$. They thus carry the same factor $\varepsilon$ as the portal. The length $n$ of the chain enters all the decay widths in the same manner, and $\varepsilon$ cancels in the ratio of any direct channel to $\chi\to N_Is$. The channel that dominates is therefore not selected by the clockwork chain, but by the lepton-number spurion and the scale $\Lambda$. For the dimension-six operator $(\partial_\mu s)(L_aH)\sigma^\mu\psi_n^\dagger/(f\Lambda)$, which violates lepton number by two units and thus comes with the spurion $\mu/\Lambda$, one power of $1/\Lambda$ is carried by the operator itself and one by the spurion, while the vacuum expectation value of the Higgs doublet brings a factor $v/\Lambda$, so that
\begin{equation}
\frac{y_{\rm direct}}{y_I}\sim\frac{c'}{c}\,\frac{v\,\mu}{\Lambda^2}\simeq4\times10^{-26},
\end{equation}
implying 
$\Gamma({\rm direct})/\Gamma(\chi\to N_Is)\sim2\times10^{-51}$, 
with $\mu\simeq M_\chi=10^9~\mathrm{GeV}$ and $\Lambda=\bar M_{\rm Pl}$. The dimension-seven operator $(\partial_\mu s)(L_aH)\sigma^{\mu\nu}\partial_\nu\psi_n/(f\Lambda^2)$ conserves lepton number and does not need the spurion, but it is suppressed by the additional power of $1/\Lambda$, partly compensated by the derivative acting on $\chi$, which gives $M_\chi$, so that it is suppressed by the same factor $vM_\chi/\Lambda^2\simeq4\times10^{-26}$. The decay $\chi\to s\,LH$ through a virtual $N_I$ is not suppressed by $\Lambda$ but by the neutrino Yukawa coupling $Y\sim10^{-13}$ of the second vertex and by the three-body phase space, which gives $\Gamma/\Gamma(\chi\to N_Is)\sim Y^2/16\pi^2\sim10^{-27}$. All of these operators involve $\psi_n$ and thus carry the same amplitude $\varepsilon$ as the portal. Overall, the channel $\chi\to N_Is$ consequently dominates by a huge margin.

The $Z_2$ symmetry and the lepton number are global symmetries, and quantum gravity is believed to violate global symmetries~\cite{Kallosh:1995hi,Banks:2010zn,Krauss:1988zc}. The $Z_2$ symmetry should therefore be understood either as the remnant of a gauged symmetry, a discrete gauge symmetry, or as protected up to a sufficiently high order, for instance by embedding it in a $\mathbb{Z}_N$ with large $N$. This is the minimal assumption on the ultraviolet completion of the model.

%%%%%%%%%%%%%%%%%%%%%%%%%%%%%%%%%%%%%%%%%%%%%%%%%%%%%%%%%
\section{Higgs hierarchy}
\label{sec:higgs}
%%%%%%%%%%%%%%%%%%%%%%%%%%%%%%%%%%%%%%%%%%%%%%%%%%%%%%%%%

The Higgs mass parameter is sensitive to the mass of any state to which it couples.
In particular, a DM candidate with $M_\chi\sim10^{9}~\mathrm{GeV}$, accompanied by gears of mass $m_g\approx5\times10^{9}~\mathrm{GeV}$, would reintroduce the hierarchy problem as soon as it communicated with the Higgs doublet, in the same way that heavy right-handed neutrinos of the type-I seesaw mechanism do~\cite{Vissani:1997ys,Casas:2004gh,Clarke:2015gwa,Brivio:2017dfq}. Because the Higgs and SHDM sectors are connected only through the $Z_2$-odd portal, the hierarchy problem does not arise in the present model, and the longevity of the SHDM is thus not obtained at the price of a new naturalness problem. The aim of this section is to show that this is indeed the case, by examining the few contributions that this structural fact does not forbid.

\begin{table*}[!t]
\centering
\begin{tabular}{p{5.5cm}p{11cm}}
\toprule
Source & Estimate of $\delta m_H^2$ \\
\midrule
Direct Higgs--$\chi$ or gear coupling & none: forbidden by $Z_2$ \\
$N$ loop with Yukawa $Y$ & negligible: $Y^2M_N^2/16\pi^2\sim10^{-66}~\mathrm{GeV}^2$ \\
Derivative portal (two loops, an $N$ self-energy insertion in the $L$--$N$ loop) & negligible: $\propto Y^2c^2(m_g/f)^2m_g^2/(16\pi^2)^2\sim10^{-23}~\mathrm{GeV}^2$ \\
$(\partial s)^2|H|^2/f^2$ & negligible: $\sim c_Hm_s^4/(16\pi^2f^2)$  \\
Radial mode $\rho$ with $\lambda_{\varphi H}|\varphi|^2|H|^2$ & acceptable: $\sim\lambda_{\varphi H}m_\rho^2/16\pi^2 < (100\,\mathrm{GeV})^2$ for $\lambda_{\varphi H}\lesssim10^{-26}$ with $f=10^{16}~\mathrm{GeV}$\\
Gravitational corrections from the heavy gears  & acceptable : $\sim n\,m_g^4/(16\pi^2\bar M_{\rm Pl}^2)\simeq15~\mathrm{GeV}^2$ for $n=22$ gears of mass $m_g\approx5\times10^{9}~\mathrm{GeV}$ \\
\bottomrule
\end{tabular}
\caption{Contributions to the Higgs mass.}
\label{tab:higgs}
\end{table*}

The $Z_2$ symmetry makes the Higgs blind to the SHDM sector at the level of couplings, since no term of the Lagrangian contains the Higgs together with an odd number of odd fields. In particular, there is no Higgs--$\chi$ or Higgs--gear coupling of the form $\bar\chi\chi H^\dagger H$ at the renormalisable level, nor a Yukawa interaction with a lepton doublet. The only paths from the Higgs to the SHDM sector therefore go through the portal, which requires two $Z_2$-odd fields, $\chi$ or a gear on the one hand and $s$ on the other, to be connected to an $N$. The loops involving the RHNs, the masses of which are many orders of magnitude below $M_\chi$ and the Yukawa couplings of which are of order $10^{-13}$, contribute negligibly (Figure~\ref{fig:higgs_diagrams}a), and the shift symmetry protects $s$ as shown in Section~\ref{sec:s}. The estimates of all contributions are summarised in Table~\ref{tab:higgs}.

\begin{figure}[t]
\centering
\begin{tikzpicture}[scale=1.0, every node/.style={font=\small}]
 % box: A bottom-left, B bottom-right, C top-right, D top-left
 \coordinate (A) at (0,0); \coordinate (B) at (2.2,0);
 \coordinate (C) at (2.2,2.2); \coordinate (D) at (0,2.2);
 \draw[thick,->-=0.55] (A) -- (B) node[midway,below] {$N$};
 \draw[thick,->-=0.55] (B) -- (C) node[midway,right] {$\psi$};
 \draw[thick,->-=0.55] (C) -- (D) node[midway,above] {$N$};
 \draw[thick,->-=0.55] (D) -- (A) node[midway,left] {$L$};
 \draw[dashed] (A) -- ++(-0.9,-0.9) node[left] {$H$};
 \draw[dashed] (D) -- ++(-0.9,0.9) node[left] {$H^\dagger$};
 \draw[dashed] (B) -- ++(0.9,-0.9) node[right] {$\varphi$};
 \draw[dashed] (C) -- ++(0.9,0.9) node[right] {$\varphi^*$};
 \foreach \p in {A,B,C,D} \fill (\p) circle (1.6pt);
 \node at (0.3,0.3) {$Y$}; \node at (0.3,1.9) {$Y$};
 \node at (1.85,0.3) {$y_\varphi$}; \node at (1.85,1.9) {$y_\varphi$};
\end{tikzpicture}
\caption{Leading radiative generation of the portal $\lambda_{\varphi H}|\varphi|^2|H|^2$ from a box of $N$, $\psi$ and $L$, with two Yukawa couplings $Y$ to the Higgs doublet and two couplings $y_\varphi$ of $\varphi$ to the dark fermions. It gives $\lambda_{\varphi H}\sim y_\varphi^2Y^2/16\pi^2$.}
\label{fig:lambda_box}
\end{figure}
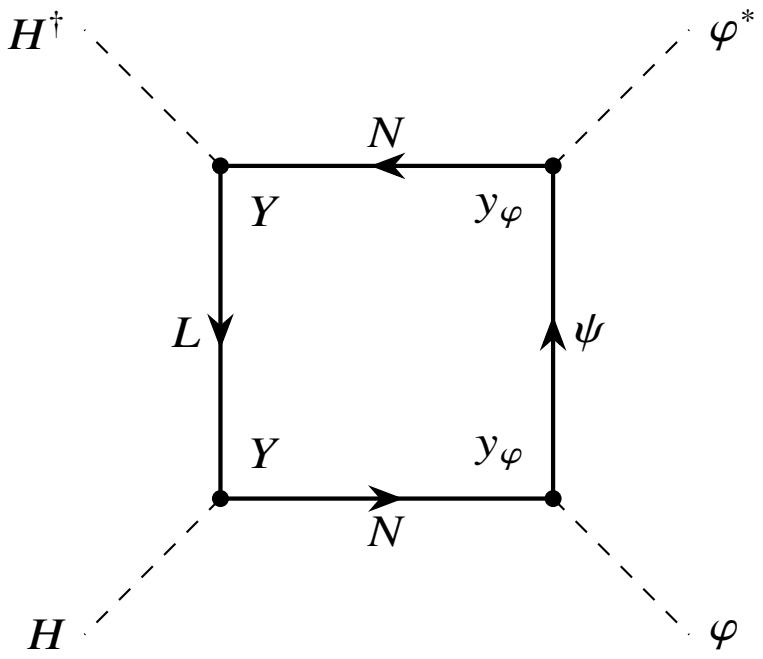

However, there are two sensitivities. The first, depicted in Figure~\ref{fig:higgs_diagrams}b, is the radial mode $\rho$, which is $Z_2$-even and of mass $m_\rho\sim f$. The portal $\lambda_{\varphi H}|\varphi|^2|H|^2$ shifts the Higgs mass by $\delta m_H^2\sim\lambda_{\varphi H}m_\rho^2/16\pi^2$, so that $\delta m_H^2\lesssim(100~\mathrm{GeV})^2$ requires $\lambda_{\varphi H}\lesssim16\pi^2(100~\mathrm{GeV})^2/m_\rho^2\approx1.6\times10^{-26}$ for $f=10^{16}~\mathrm{GeV}$. This coupling is technically natural to set to zero, since it is not generated at tree level and its leading radiative generation, shown in Figure~\ref{fig:lambda_box}, comes from a box of $N$, $\psi$ and $L$, in which the two Yukawa couplings $Y\sim10^{-13}$ of the Higgs doublet to $L$ and $N$ are combined with two couplings $y_\varphi$ of $\varphi$ to the dark fermions in the ultraviolet completion. It is of order $y_\varphi^2Y^2/16\pi^2\sim10^{-28}y_\varphi^2$. This is safe for $f=10^{16}~\mathrm{GeV}$.

The second sensitivity, depicted in Fig.~\ref{fig:higgs_diagrams}c, is gravitational. Loop corrections from the heavy gears, mediated by gravity, could generate Higgs mass terms scaling as $\delta m_H^2\sim n\,m_g^4/(16\pi^2\bar M_{\rm Pl}^2)\simeq15~\mathrm{GeV}^2$ for a chain of $n=20$--$25$ gears, well below $(100~\mathrm{GeV})^2$. This estimate relies on the chiral protection of the operator $\bar\chi\chi H^\dagger H$, which can only arise with the insertion of a chirality-breaking mass of the chain. The contributions of the gears are thus restricted to the combinations in which these masses appear in pairs, and a Planck-suppressed operator of dimension five is not generated at leading order. Without this protection, the gravitational estimate would increase to $\sim3\times10^{6}~\mathrm{GeV}^2$, which is the reason why we do not push $M_\chi$ beyond $\sim10^{10}$--$10^{11}~\mathrm{GeV}$. Hence, within these assumptions, the introduction of the SHDM sector does not generate a hierarchy problem of its own.

%%%%%%%%%%%%%%%%%%%%%%%%%%%%%%%%%%%%%%%%%%%%%%%%%%%%%%%%%
\section{Observational constraints}
\label{sec:constraints}
%%%%%%%%%%%%%%%%%%%%%%%%%%%%%%%%%%%%%%%%%%%%%%%%%%%%%%%%%

\subsection{Extragalactic neutrino flux}
\label{sec:flux}

In the decay $\chi\to N_Is$ with massless final states, each decay produces one RHN of energy $E_0=M_\chi/2$, which converts into an active neutrino of flavour $a$ with a probability that depends on the distance travelled. The comoving number density of $\chi$ is constant, since the lifetime exceeds the age of the Universe by many orders of magnitude, so that the number of decays per unit of cosmic time and per unit of comoving volume is $n_\chi^{(0)}/\tau_\chi$ at all redshifts, with $n_\chi^{(0)}=\Omega_{\rm DM}\rho_c/M_\chi$ the present mean density. A neutrino emitted at the redshift $z$ with the energy $E_0$ is observed with the energy $E=E_0/(1+z)$. The Universe being transparent to neutrinos of these energies, the observed flux is the sum of the contributions of all the redshifts along the line of sight, each one being weighted by the cosmic time elapsed, $\mathrm{d}t=\mathrm{d}z/[(1+z)\mathcal{H}(z)]$. Two further factors of $(1+z)$ appear in this sum, and they both cancel. The first is the physical density of $\chi$ at emission, which is larger than the present one by $(1+z)^3$ and is exactly compensated by the dilution of the flux by the expansion, $(1+z)^{-3}$. The second is the relation $\mathrm{d}E_0=(1+z)\,\mathrm{d}E$ between the energy intervals at emission and at detection, which converts the spectrum per unit of emitted energy into a spectrum per unit of detected energy, and which compensates the factor $(1+z)$ of $\mathrm{d}t$. We thus obtain the neutrino flux on Earth as
\begin{multline}
\frac{\mathrm{d}\Phi_a}{\mathrm{d}E}=\frac{n_\chi^{(0)}\,c}{4\pi\,\tau_\chi} \sum_I{\rm BR}_I\,\big|U_{a\,i_I}\big|^2  \\
\times \int_0^\infty\frac{\mathrm{d}z}{\mathcal{H}(z)} \,P_I(z)\;\delta\big(E\,(1+z)-E_0\big),
\end{multline}
where $i_I$ is the mass eigenstate forming the pseudo-Dirac pair with $N_I$, so that $|U_{a\,i_I}|^2$ is the flavour content of the active partner and ${\rm BR}_I$ is the branching ratio into $N_I$. We use the $\Lambda$CDM model with $h=0.674$, $\Omega_m=0.315$ and $\Omega_{\rm DM}h^2=0.12$~\cite{Planck:2018vyg}. As the line is monochromatic at emission, the integral over redshift is removed by the delta function, which fixes $1+z_\star=M_\chi/(2E)$, and the flux per flavour $a$ is
\begin{multline}
\frac{\mathrm{d}\Phi_a}{\mathrm{d}E}=\frac{\Omega_{\rm DM}\rho_c\,c}{4\pi\,M_\chi\,\tau_\chi}\,\frac{1}{E\,\mathcal{H}(z_\star)}\\
\times \sum_I{\rm BR}_I\,P_I(z_\star)\,\big|U_{a\,i(I)}\big|^2\;\Theta\!\left(\frac{M_\chi}{2}-E\right).
\label{eqn:flux}
\end{multline}
The Galactic contribution is suppressed by $P\lesssim10^{-5}$ for $L\lesssim10$~kpc. The Earth does not modify this picture. Inside the Earth, the matter potential of the active neutrinos, $V=\sqrt2\,G_Fn_e\simeq(1\text{--}5)\times10^{-13}~\mathrm{eV}$, exceeds the vacuum oscillation term $\delta m^2/2E\sim10^{-30}~\mathrm{eV}$ by many orders of magnitude for the energies considered. The mixing angle in matter is thus suppressed, $\sin2\theta_m\sim(\delta m^2/2E)/V\sim10^{-17}$, and the right-handed neutrinos remain sterile during their propagation through the Earth. The detectable flux is therefore the one that has reached the Earth as an active neutrino, with the probability of Eq.~\eqref{eqn:P_cosmo}, and Eq.~\eqref{eqn:flux} describes the whole detectable flux.

The conversion probability for the neutrinos detected at the energy $E$ is evaluated for the emission energy $E_0$. The two mass eigenstates of a pseudo-Dirac pair accumulate a relative phase $\int\delta m^2/(2E(t))\,\mathrm{d}t$ along the trajectory, which equals $\delta m^2D_c/(2E_0)$ with $D_c(z)=c\int_0^z\mathrm{d}z'/\mathcal{H}(z')$ the comoving distance, and hence 
\begin{equation}
P_I(z_\star)=\sin^2\!\left(\frac{\delta m_I^2\,D_c(z_\star)}{4E_0}\right),
\label{eqn:P_cosmo}
\end{equation}
which coincides with Eq.~\eqref{eqn:Posc} for $L=D_c$ at small redshift and averages to $1/2$ once the phase has varied by more than $\pi$. For $\delta m^2=4\times10^{-12}~\mathrm{eV}^2$ and $E_0\simeq3\times10^{8}~\mathrm{GeV}$, the averaging is reached at $D_c\gtrsim L_{\rm osc}/2\simeq3$~Mpc, that is, for $z\gtrsim7\times10^{-4}$, and for $\delta m^2=4\times10^{-13}~\mathrm{eV}^2$ at $z\gtrsim7\times10^{-3}$. These results depend only weakly on the values of $\delta m^2$  since $L_{\rm osc}\ll D_c$ for the redshifts of interest.

The shape and the size of the flux are better seen on the energy flux. Defining $\Phi_0\equiv\Omega_{\rm DM}\rho_c\,c/(8\pi \mathcal{H}_0\tau_\chi)$, Eq.~\eqref{eqn:flux} becomes
\begin{equation}
E^2\frac{\mathrm{d}\Phi_a}{\mathrm{d}E}=\Phi_0\,\frac{2E}{M_\chi}\,\frac{\mathcal{H}_0}{\mathcal{H}(z_\star)}\sum_I{\rm BR}_I\,P_I(z_\star)\,\big|U_{a\,i(I)}\big|^2,
\label{eqn:flux_E2}
\end{equation}
with the normalisation of the energy flux
\begin{equation}
\Phi_0\simeq2\times10^{-12}\left(\frac{10^{25}~\mathrm{yr}}{\tau_\chi}\right)\,\mathrm{GeV\,cm^{-2}\,s^{-1}\,sr^{-1}}.
\end{equation}
Below the cut-off $E=M_\chi/2$, the energy flux falls as $E^{5/2}$ as long as the expansion is dominated by matter, since $\mathcal{H}_0/\mathcal{H}(z_\star)\propto(1+z_\star)^{-3/2}$, and more slowly at the smallest redshifts where the cosmological constant matters. The energy flux is also the sum of the contributions of the two pairs, whose flavour weights $|U_{a\,i(I)}|^2$ differ; its flavour composition at the Earth is thus not exactly democratic. We neglect the secondary products of the interactions of the neutrinos during propagation, which are negligible at these energies in the absence of a sizeable target, the relic neutrino background being far below the $Z$ resonance.

\begin{figure}[t]
\centering
\includegraphics[width=\linewidth]{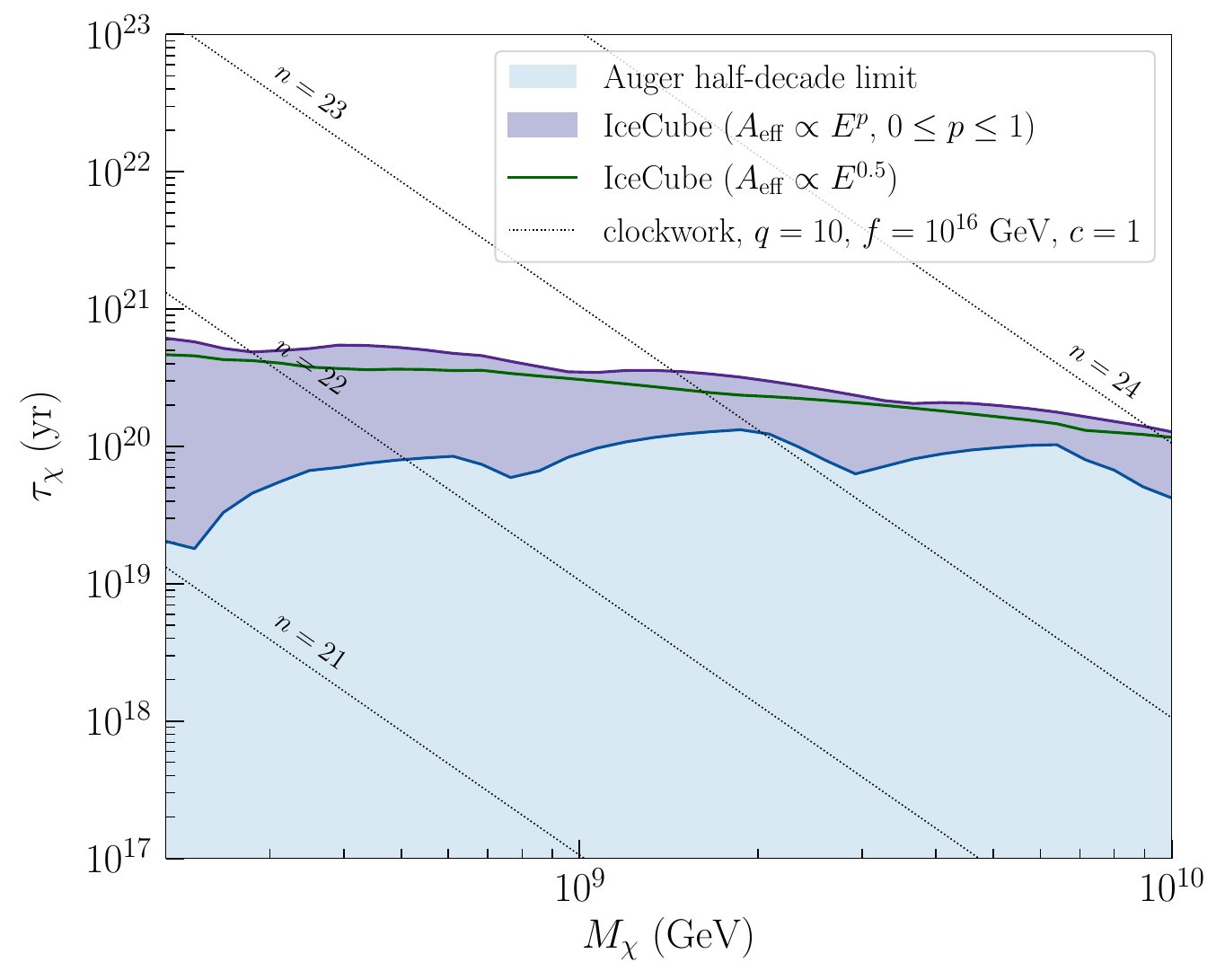}
\caption{Lower bounds on the lifetime of $\chi$ as a function of its mass. The light blue region is excluded by the limit on $E^2\mathrm{d}\Phi/\mathrm{d}E$ inferred from the Auger data, while the light violet one stands for the IceCube exclusion for $0\le p\le1$, the green line corresponding to $p=0.5$. The dotted lines show the clockwork predictions for $q=10$, $f=10^{16}\,\mathrm{GeV}$, $c=1$ and $n=21$--$24$.}
\label{fig:limits}
\end{figure}

\subsection{Constraints}
\label{sec:limits}

Typical bounds on the lifetime of SHDM amount to $\tau_\chi \gtrsim 10^{23}\,\mathrm{yr}$ when prompt emission into SM states is considered~\cite{Ishiwata:2019aet,Alcantara:2019sco,Berat:2022iea,IceCube:2022clp,PierreAuger:2023vql}, and even to $\tau_\chi \gtrsim 10^{24}\,\mathrm{yr}$ when the secondary gamma-ray emission from prompt $\mathrm{e}^+\mathrm{e}^-$ final states is taken into account~\cite{Deligny:2024fyx}. These bounds rely on electromagnetic and hadronic cascades, hence they are not applicable here: the decay $\chi\to N_Is$ produces no SM particle in the final state, and the oscillated neutrinos reach the Earth without any cascade. Only neutrinos therefore matter, so that the relevant constraints are the flux limits from the Pierre Auger Observatory and IceCube. 

\paragraph{The Pierre Auger Observatory.} The limit on the energy flux $E^2\mathrm{d}\Phi/\mathrm{d}E$ obtained at the Pierre Auger Observatory is mostly sensitive to $\upnu_\uptau$ in the range $10^{17}$--$10^{19.5}\,\mathrm{eV}$, through the Earth-skimming channel; the details of the analysis are given in Ref.~\cite{PierreAuger:2019ens}, and the latest update in Ref.~\cite{PierreAuger:2025was}. We compare our predicted flux directly with the published differential limit, which is given for a single flavour in half-decade bins of energy and has been derived for a flux $\propto E^{-2}$ inside each bin, at $90\%$ CL and for a zero-event observation. Since the flux of Eq.~\eqref{eqn:flux_E2} is not exactly flat in $E^2\mathrm{d}\Phi/\mathrm{d}E$, we average it over each half-decade bin and require, bin by bin, that this average, evaluated for the $\upnu_\uptau$ component, lies below the published limit. As the flux scales as $1/\tau_\chi$, the strongest bin directly yields a lower bound on the lifetime.

\paragraph{IceCube.} The limit on $E^2\mathrm{d}\Phi/\mathrm{d}E$ obtained in IceCube stems from the $12.6$-year extremely-high-energy analysis~\cite{IceCubeCollaborationSS:2025jbi}, given for a flux $\propto E^{-1}$ in one energy decade and for all flavours. It is derived from a binned Poisson likelihood in the space of reconstructed direction and deposited energy, in the presence of a nuisance astrophysical flux of TeV--PeV neutrinos, and systematic uncertainties are included through pseudo-experiments. The deposited energy is only a proxy of the neutrino energy, with a resolution of the order of $0.5$--$0.8$ decade; the zenith distribution being the main discriminant between a high-energy component and the astrophysical flux measured at lower energies. Since our flux is not an $E^{-1}$ box, we compare equal numbers of events, assuming an effective area $A_\mathrm{eff}\propto E^{p}$ inside each decade with $0\le p\le 1$. 

\paragraph{Lower bound on the lifetime.} For each experiment, the bound follows from the linear scaling of the energy flux with $1/\tau_\chi$. We thus require the neutrino energy flux of Eq.~\eqref{eqn:flux_E2} to lie below the limits of both experiments. Since the spectrum is not flat in $E^2\mathrm{d}\Phi/\mathrm{d}E$ and is cut off at $E=M_\chi/2$, the comparison is performed bin by bin, with the binning and the flavour convention of each experiment. The result is shown in Fig.~\ref{fig:limits} for $2\times10^{8}\le M_\chi\le10^{10}\,\mathrm{GeV}$. The strongest constraints stem from IceCube, the Auger limits being weaker by factors of a few. The bound varies only mildly with $M_\chi$ and reads $\tau_\chi\gtrsim(1\text{--}5)\times10^{20}\,\mathrm{yr}$ over this range. In the clockwork realisation, this excludes $n\le22$ for $f=10^{16}\,\mathrm{GeV}$.

\paragraph{Other constraints.} The thermal production of the RHNs and the corresponding $\Delta N_{\rm eff}$ are negligible in the low-reheating scenario considered here. For temperatures $T\le T_{\rm RH}=0.5$~GeV, the electroweak symmetry is broken and the right-handed component of $N$ can only be produced through its mixing with the active neutrinos, via helicity-flip scatterings suppressed by $(m_\upnu/T)^2$, with a rate $\Gamma\sim m_\upnu^2 G_F^2 T^3$. This gives $\Gamma/\mathcal{H}\sim10^{-13}$ at $T=T_{\rm RH}$, which increases linearly with $T$ and is therefore dominated by the reheating epoch, so that $n_N/n_\mathrm{eq}\lesssim10^{-13}$ and $\Delta N_{\rm eff}\sim10^{-13}$, well below the current limits $\Delta N_{\rm eff}\sim0.3$~\cite{Planck:2018vyg,Abazajian:2019oqj,Luo:2020sho}. On the other hand, the derivative portal to $s$ does not thermalise $N$ or $s$, since it involves $\chi$, the abundance of which is non-thermal. Overall, there is consequently no dangerous contribution to $\Delta N_{\rm eff}$ that could have changed the expansion history of the Universe. 

The pseudo-Dirac structure of the RHNs is constrained by the absence of oscillation effects in the neutrino data. Values of order $\delta m^2_{2}\lesssim10^{-11}$--$10^{-12}\,\mathrm{eV}^2$ are given by solar neutrinos for the pairs mixing with the two lightest active states, whereas atmospheric, accelerator and reactor data only give $\delta m^2_3\lesssim10^{-5}\,\mathrm{eV}^2$ for the third one, solar data being insensitive to it because of the smallness of $\theta_{13}$~\cite{deGouvea:2009fp}. Observations of astrophysical sources with IceCube probe much smaller splittings, down to $\sim10^{-21}\,\mathrm{eV}^2$~\cite{Carloni:2022cqz}, for which the oscillation phase is of order one over astrophysical baselines. The values of interest here, $\delta m^2\sim10^{-13}$--$10^{-11}\,\mathrm{eV}^2$ (Eq.~\eqref{eqn:dm2}), correspond to oscillation lengths of the order of $10\,\mathrm{Mpc}$ and are thus unconstrained by terrestrial data, while remaining compatible with the solar bounds for the benchmark values of Sec.~\ref{sec:flux}.

%%%%%%%%%%%%%%%%%%%%%%%%%%%%%%%%%%%%%%%%%%%%%%%%%%%%%%%%%
\section{Epilogue: KM3-230213A event}
\label{sec:epilogue}
%%%%%%%%%%%%%%%%%%%%%%%%%%%%%%%%%%%%%%%%%%%%%%%%%%%%%%%%%

The KM3NeT Collaboration reported the detection of a muon of $\sim120$~PeV, corresponding to a neutrino of energy $220^{+570}_{-110}$~PeV~\cite{KM3NeT:2025npi}. For an $E^{-2}$ spectrum with flavour equipartition over the central 90\% energy range, $72$~PeV--$2.6$~EeV, the inferred energy flux per flavour is $E^2\,\mathrm{d}\Phi/\mathrm{d}E=5.8^{+10.1}_{-3.7}\times10^{-8}$~GeV~cm$^{-2}$~s$^{-1}$~sr$^{-1}$, in tension with the energy-flux limits obtained at the Pierre Auger and IceCube observatories. 
 
The models proposed so far to explain KM3-230213A with a decaying superheavy particle fall essentially into three families. The first one relies on a $LHN$-type portal, in which a heavy neutrino-like fermion or a heavy right-handed neutrino decays into $\nu+H$~\cite{Kohri:2025bsn,Capozziello:2026iop,Cline:2026uax,Goncalves:2026ofv,Borah:2025igh}. The second one involves a dark $U(1)$ gauge boson that mixes kinetically with the hypercharge and decays mostly into quarks and charged leptons~\cite{Su:2025qzt,Khan:2025dht,Khan:2025gxs,Barman:2025hoz,Dvali:2025ktz}. The third one gathers more specific mechanisms, such as DM produced by the evaporation of primordial black holes, the inflaton as DM, or a supersymmetric multicomponent sector~\cite{Singh:2025iyb,Murase:2025uwv,Jho:2025gaf}. Three features distinguish the present model from these proposals. First, the coupling required by the lifetime, $y\sim10^{-26}$--$10^{-31}$, is generally imposed, or obtained through a strongly tuned parameter, whereas it emerges here from the clockwork mechanism without fine-tuning apart from the neutrino sector, common to all models of this kind. Second, the final states of these models contain SM particles, so that electroweak or QCD cascades give rise to gamma rays and to a Galactic contribution constrained by multi-messenger data~\cite{Aloisio:2025nts}, whereas the final states are here free of cascades and only extragalactic, isotropic neutrinos are detectable. Third, the question of the Higgs hierarchy is not addressed in most of them, while the $LH$ portal generically makes it acute, in contrast with Section~\ref{sec:higgs}.

\begin{figure}[t]
\centering
\includegraphics[width=\columnwidth]{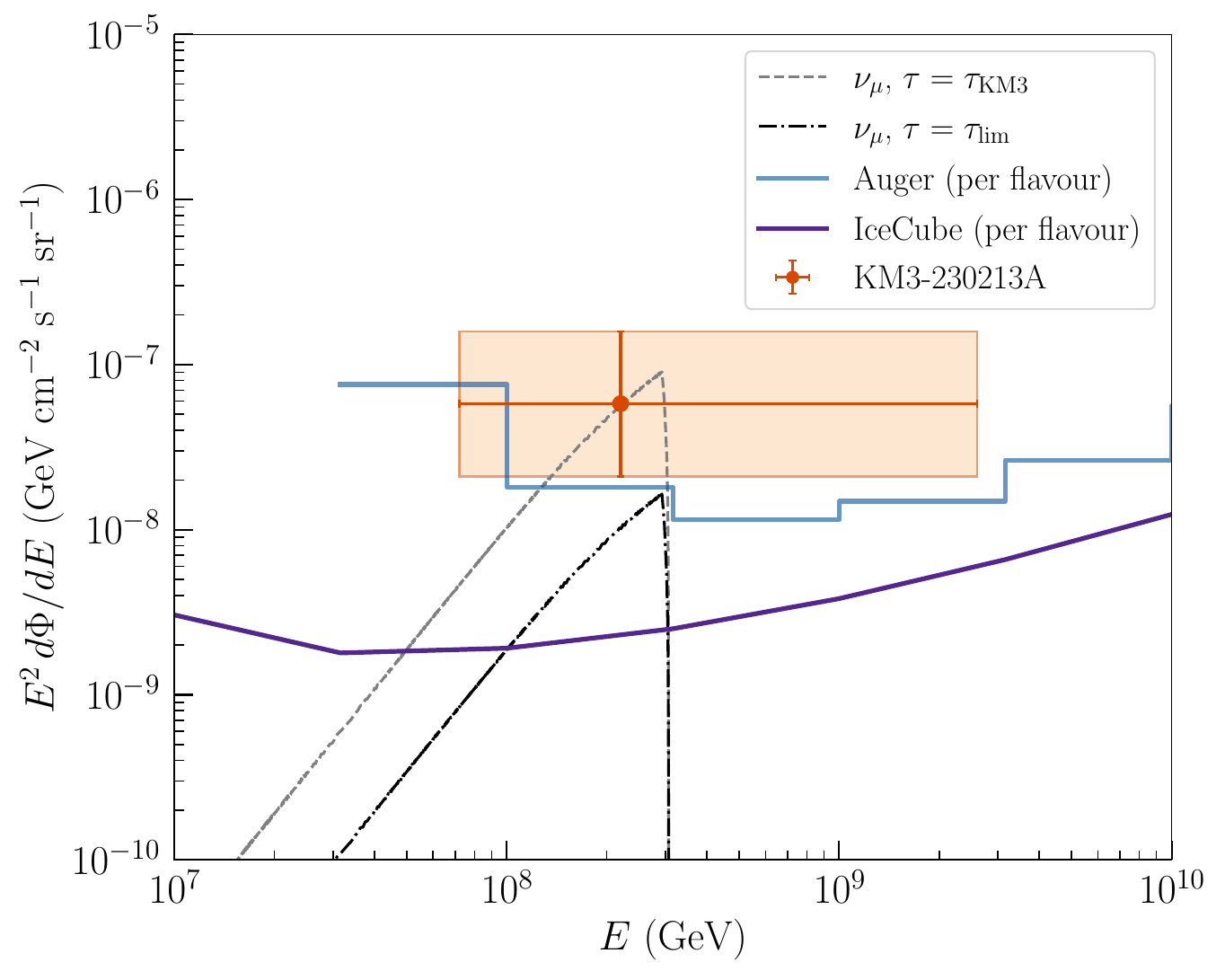}
\caption{Spectrum of extragalactic muon neutrinos for $M_\chi=6\times10^{8}$~GeV and ${\rm BR}=(0,1)$, for the lifetime $\tau_{\rm KM3}$ reproducing the central flux of KM3-230213A in the event prescription (grey dashed line) and for the combined lower bound $\tau_{\rm lim}$ on $\tau_\chi$ (black dash-dotted line). The orange marker and band show the central value at $220$~PeV and the $90\%$ interval of the per-flavour flux measured by KM3NeT over the energy range $72$~PeV$-2.6$~EeV, assuming an $E^{-2}$ spectrum. The blue and purple lines are the Auger and IceCube differential upper limits, respectively, rescaled to a single flavour.}
\label{fig:spectrum}
\end{figure}

\begin{figure}[t]
\centering
\includegraphics[width=\columnwidth]{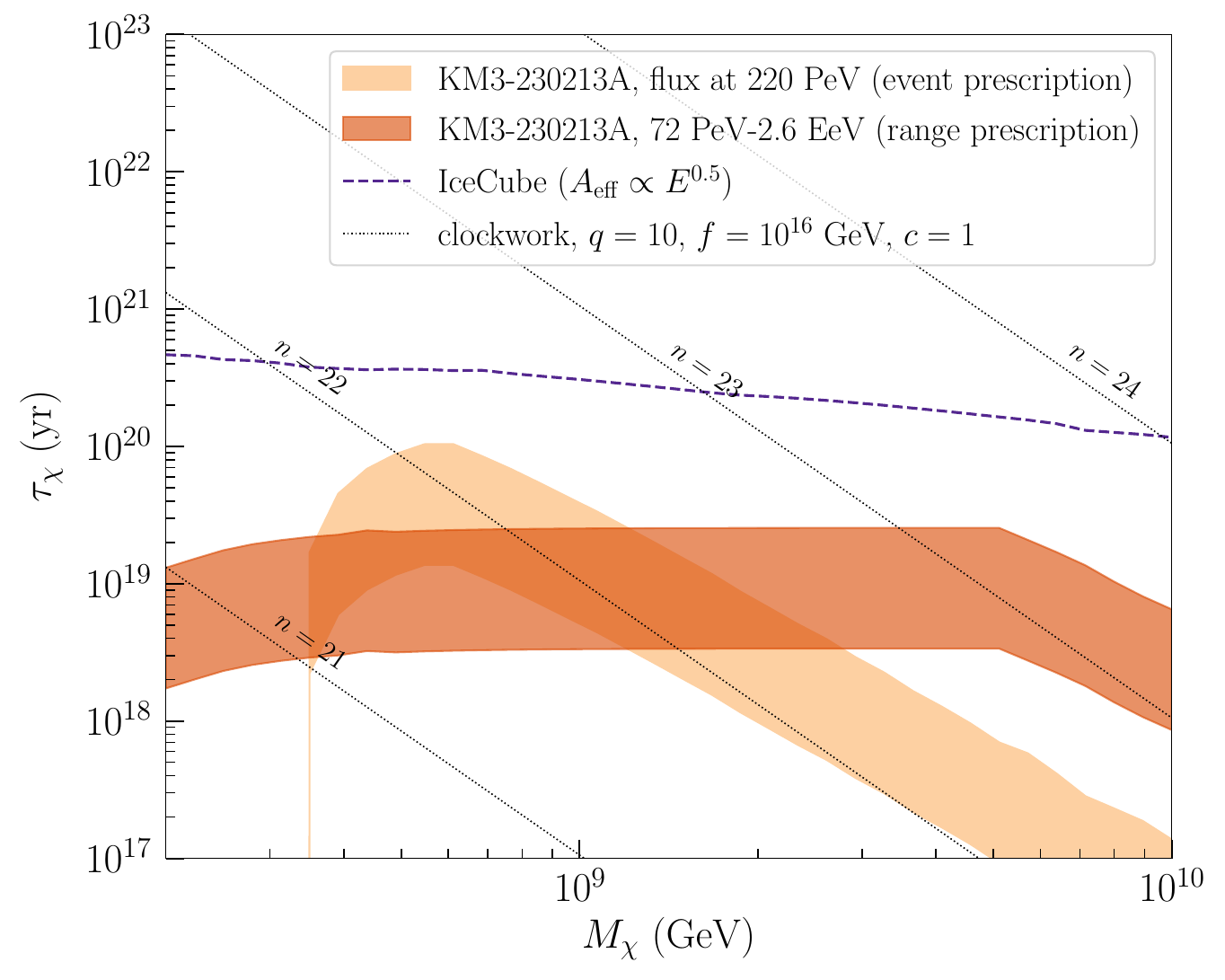}
\caption{Same as Figure~\ref{fig:limits}, with the lifetime reproducing the energy flux inferred from KM3-230213A (blue): the band is the 90\% range of the flux at $E=220$~PeV and the solid line is its central value, with equipartition of flavours and ${\rm BR}_1={\rm BR}_2=1/2$. The dashed line is the central value with the range prescription. The vertical edge at $M_\chi\simeq2.5\times10^{8}$~GeV is the energy below which the cut-off lies below the $\pm0.25$ dex window around 220 PeV.}
\label{fig:km3}
\end{figure}

The energy flux inferred from the single event is obtained under the assumption of a customary $E^{-2}$ shape. A direct comparison with the energy flux predicted by the model, which concentrates just below $M_\chi/2$, is thus not straightforward. This is illustrated in Figure~\ref{fig:spectrum} for $M_\chi=6\times10^{8}$~GeV and ${\rm BR}=(0,1)$, where the spectrum cuts off at $M_\chi/2=300$~PeV, the energy of the event thus lies just below the edge of the spectrum, whereas the quoted flux extends over more than one decade in energy. In the absence of a precise knowledge of the effective area of KM3NeT, we consider below two prescriptions that bracket the matching. In the first one, which we call the event prescription, the model flux, smoothed over $\pm 0.25$ dex, is matched to the quoted energy flux at $E=220$~PeV. In the second one, the range prescription, the average of $E^2\,\mathrm{d}\Phi/\mathrm{d}E$ over the logarithm of the energy between $72$~PeV and $2.6$~EeV is matched, which counts the region above the cut-off as an absence of flux. In Figure~\ref{fig:km3}, we show the lifetime required for the event in the plane $(M_\chi,\tau_\chi)$, together with the IceCube exclusion region of Figure~\ref{fig:limits}. In the following, we define the tension as $R=\tau_{\rm lim}/\tau_{\rm KM3}$, where $\tau_{\rm KM3}$ is the lifetime that reproduces the central flux and $\tau_{\rm lim}$ is the lower bound.

For $M_\chi=10^9$~GeV and equal branching ratios (that is, $c_1=c_2$), the tension is $R\simeq22$ for the event prescription and $R\simeq34$ for the range prescription. Three factors can reduce it, though. The first is the position of the cut-off: for $M_\chi=(4.5\text{--}6)\times10^8$~GeV, the cut-off lies at $(2.3\text{--}3)\times10^8$~GeV, next to the energy of the event, so that the flux of the model is concentrated where the event was observed and the lifetime required to reproduce it increases. The lower bound on the lifetime, which is dominated by IceCube, hardly changes, since the cut-off lies close to the energies at which the IceCube limit is the most stringent, whereas it lies below the energies at which the Pierre Auger Observatory is most sensitive. The second is the flavour composition. The event is a muon track, whereas the Auger limit comes almost exclusively from $\nu_\uptau$ at these energies, and the two pairs of RHNs have different flavour content, $|U_{\upmu3}|^2\simeq0.56$ and $|U_{\uptau3}|^2\simeq0.42$ for $\nu_3$. Selecting the pair attached to $\nu_3$ through $c_1\ll c_2$ reduces the tension by a factor of about $1.7$. The third is the uncertainty on the flux itself, since the lower end of the 90\% range is $2.76$ times below the central value. The numbers are given in Table~\ref{tab:tension}.

\begin{table*}[th]
\centering
\begin{tabular}{lccccc}
\toprule
Configuration & $\tau_{\rm lim}$ [yr] & $\tau_{\rm KM3}$ [yr] (event) & $R$ (event) & $\tau_{\rm KM3}$ [yr] (range) & $R$ (range)\\
\midrule
$M_\chi=10^{9}$~GeV, ${\rm BR}=(\tfrac12,\tfrac12)$ & $3.1\times10^{20}$ & $1.4\times10^{19}$ & $22$ & $9\times10^{18}$ & $34$\\
$M_\chi=6\times10^{8}$~GeV, ${\rm BR}=(\tfrac12,\tfrac12)$ & $3.6\times10^{20}$ & $3.9\times10^{19}$ & $9.2$ & $9\times10^{18}$ & $40$\\
$M_\chi=6\times10^{8}$~GeV, ${\rm BR}=(0,1)$, $\nu_\upmu$ flux & $3.6\times10^{20}$ & $6.5\times10^{19}$ & $5.5$ & $1.5\times10^{19}$ & $24$\\
same, lower end of the 90\% flux range & $3.6\times10^{20}$ & $1.8\times10^{20}$ & $2.0$ & $4.1\times10^{19}$ & $8.7$\\
\bottomrule
\end{tabular}
\caption{Tension $R=\tau_{\rm lim}/\tau_{\rm KM3}$ for the two matching prescriptions, with $\delta m^2=(4\times10^{-13},4\times10^{-12})~\mathrm{eV}^2$ and the IceCube $12.6$-year limit. The notation ${\rm BR}=(0,1)$ stands for the decay proceeding through $N_2$, the partner of $\nu_3$.}
\label{tab:tension}
\end{table*}

With the best choices, the tension is reduced to $R\simeq2$ in the event prescription and to $R\simeq9$ in the range prescription. The two prescriptions differ by a factor of about four to five for $M_\chi=6\times10^{8}$~GeV, whereas the difference is only a factor of about $1.5$ for $M_\chi=10^{9}$~GeV. For $M_\chi=6\times10^{8}$~GeV, $f=10^{16}$~GeV, $q=10$ and $c=1$, the chain with $n=22$ gives $\tau_\chi\simeq5\times10^{19}$~yr, which is of the order of the lifetime required by the event in the event prescription but a factor of about seven below the limit.

\section{Summary and outlook}
\label{sec:conclusion}

We have presented a mechanism by which a superheavy fermion can decay with a lifetime well in excess of the age of the Universe without a tiny coupling being introduced by hand. The DM particle is the zero mode of a clockwork chain, the mass being generated by a Majorana term, and the exponentially suppressed amplitude of this mode at the opposite end of the chain controls the width of the decay $\chi\to N s$, the lifetime being tuned only through the integer length of the chain, with each additional site increasing it by a factor $q^2$. A $Z_2$ symmetry, the locality of the interactions and an approximate lepton-number symmetry forbid the faster decay channels, and the same symmetries keep the Higgs mass free of corrections from the SHDM sector, the two remaining sensitivities, the radial partner of the pseudo-Goldstone boson and gravitational corrections from the heavy gears, being under control within the assumptions stated in Section~\ref{sec:higgs}. Some small parameters remain in the neutrino sector, but they are common to all models with pseudo-Dirac-like neutrino masses~\cite{Wolfenstein:1981kw,Petcov:1982ya,Beacom:2003eu} and are unrelated to the lifetime of the DM particle.

The mechanism has distinctive signatures. Since the final states of the decay contain no SM particle, no electroweak or QCD cascade is initiated, hence no gamma rays are produced, and the corresponding bounds that constrain standard SHDM decays do not apply. Active neutrinos appear only through the oscillation of the pseudo-Dirac right-handed neutrino over cosmological distances, so that the Galactic contribution is suppressed, and the detectable flux is extragalactic and isotropic, with a cut-off at $E=M_\chi/2$. The constraints from the Pierre Auger Observatory and IceCube on this flux yield a lower bound on the lifetime of the order of $10^{20}$~yr, nearly independent of the mass, which can be met with reasonable chains.

The mechanism can be applied to the event KM3-230213A. Indeed, its  signatures, namely a neutrino-only, extragalactic and isotropic signal at the energy of the event, fit this observation qualitatively. Quantitatively, the flux inferred from a single event remains in tension with the limits, by a factor between about two and a few tens depending on the matching prescription and on the choices of mass, branching ratios and flux. We therefore do not claim that the model explains the event, but it offers a consistent and falsifiable setting in which this interpretation can be tested in the future, in particular with IceCube-Gen2 and by the next generation of radio detectors.

The clockwork chain can be viewed as a deconstruc-
ted fifth dimension~\cite{Arkani-Hamed:2001ca,Hill:2001hc}, the gears playing the role of the Kaluza--Klein modes~\cite{Giudice:2016yja}. This interpretation connects the present framework to scenarios with a tower of Kaluza--Klein states in the swampland programme, such as the dark dimension, in which a quantum gravity scale close to $10^{9}$~GeV and bulk right-handed neutrinos have been considered~\cite{Montero:2022prj,Anchordoqui:2022svl,Anchordoqui:2025xug}. We have not addressed it here and leave it for future work.

%%%%%%%%%%%%%%%%%%%%%%%%%%%%%%%%%%%%%%%%%%%%%%%%%%%%%%%%%
\appendix
%%%%%%%%%%%%%%%%%%%%%%%%%%%%%%%%%%%%%%%%%%%%%%%%%%%%%%%%%

\section{Mixing between the zero mode and the clockwork gears}
\label{app:gears}

The Majorana mass $\mu$ of Eq.~(\ref{eqn:L_M}) is the only term that couples the zero mode $\chi$ to the massive gears, and it is localised at the $\psi_0$ end of the chain. The physical SHDM state is thus the lightest eigenstate of the full $(2n+1)\times(2n+1)$ symmetric mass matrix in the basis $(\psi_0,\ldots,\psi_n,\xi_1,\ldots,\xi_n)$, rather than the exact null vector of $M_{\rm CK}$. Since the portal of Eq.~(\ref{eqn:L_portal}) involves $\psi_n$, the quantity that controls the lifetime is the component of this eigenstate on $\psi_n$, to be compared with $\varepsilon=\mathcal{N}_0\,q^{-n}$.  

Denoting by $\lambda\simeq M_\chi$ the eigenvalue and by $(\psi_j,\xi_j)$ the components of the eigenvector, the eigenvalue equations in the bulk of the chain read
\begin{eqnarray}
\label{eqn:app_bulk}
\lambda\,\xi_j&=&m\left(\psi_{j-1}-q\,\psi_j\right), \nonumber \\
\lambda\,\psi_j&=&m\left(\xi_{j+1}-q\,\xi_j\right),
\end{eqnarray}
while the equation for $\psi_0$ contains the additional term $\mu\,\psi_0$ and the one for $\psi_n$ lacks the $\xi_{n+1}$ contribution. Looking for solutions of the form $\psi_j=A\,r^j$, $\xi_j=B\,r^j$, Eqs.~(\ref{eqn:app_bulk}) yield
\begin{equation}
\label{eqn:app_disp}
\frac{\lambda^2}{m^2}=1+q^2-q\left(r+\frac{1}{r}\right).
\end{equation}
For $\lambda=0$ one recovers $r=q^{-1}$, that is the zero mode of Eq.~(\ref{eqn:vj}), the second solution $r=q$ being excluded by the boundary condition at the $\psi_n$ end. For $\lambda\neq 0$, solving Eq.~(\ref{eqn:app_disp}) to first order in $\lambda^2$ gives
\begin{equation}
\label{eqn:app_r}
r=q^{-1}\left(1+\delta\right)
\end{equation}
with 
\begin{equation}
\label{eqn:app_delta}
\delta=\frac{M_\chi^2}{m^2\,(q^2-1)}\simeq\left(\frac{M_\chi}{m_1}\right)^2\frac{q-1}{q+1},
\end{equation}
where $m_1\simeq m(q-1)$ is the mass of the lightest gear. Hence the mixing with the gears does not remove the exponential localisation: it only replaces $q$ by $q/(1+\delta)$ in the wave function, and the amplitude of the physical SHDM state on $\psi_n$ is then
\begin{equation}
\label{eqn:app_eps}
\varepsilon_{\rm eff}\simeq\varepsilon\,(1+\delta)^n\simeq\varepsilon\,\mathrm{e}^{n\delta}.
\end{equation}
The first-order admixtures of order $M_\chi/m_k$ cancel between the $\psi$ and $\xi$ components of the gears; the leading correction is of second order in $M_\chi/m_k$, but it accumulates over the $n$ sites of the chain. The lifetime of Eq.~(\ref{eqn:tau_CK}), which scales as $\varepsilon^{-2}$, is therefore only modified by the factor $\mathrm{e}^{-2n\delta}$.

\begin{figure*}[t]
\centering
\begin{tikzpicture}[scale=1.0, every node/.style={font=\small}]
  % external RHN legs
  \draw[->-=0.55] (-2.2,0) node[left] {$N_I$} -- (0,0);
  \draw[->-=0.55] (8.2,0) node[right] {$N_J$} -- (6,0);
  % vertices
  \fill (0,0) circle (2pt) node[above left] {$c_I/f$};
  \fill (6,0) circle (2pt) node[above right] {$c_J/f$};
  % scalar line
  \draw[dashed, thick] (0,0) to[bend left=70] node[above=2pt] {$s$} (6,0);
  % fermion line along the chain, both arrows pointing to the mass insertion
  \draw[->-=0.55, thick] (0,0) to[bend right=45] node[below left] {$\psi_n\!\to\!\psi_0$} (3,-2.2);
  \draw[->-=0.55, thick] (6,0) to[bend left=45] node[below right] {$\psi_n\!\to\!\psi_0$} (3,-2.2);
  % Majorana insertion mu at site 0
  \node[cross out, draw, thick, minimum size=7pt, inner sep=0pt] at (3,-2.2) {};
  \node[below=4pt] at (3,-2.2) {$\mu$};
  % brace showing the suppression
  \draw[decorate, decoration={brace, amplitude=5pt, mirror}] (-0.4,-0.4) -- (-0.4,-2.1)
        node[midway, left=6pt] {$\propto q^{-n}$};
  \draw[decorate, decoration={brace, amplitude=5pt}] (6.4,-0.4) -- (6.4,-2.1)
        node[midway, right=6pt] {$\propto q^{-n}$};
\end{tikzpicture}
\caption{Radiative generation of a Majorana mass for $N$ through an $s$--$\psi_n$ loop. The portal vertices couple $N$ to $\psi_n$, whereas the only source of $U(1)_L$ breaking, the Majorana mass $\mu$, sits at the site $0$ of the chain. The $\psi$ line must therefore cross the chain from the site $n$ to the site $0$ and back, each crossing being suppressed by the zero-mode factor $q^{-n}$, which gives the overall $q^{-2n}$ of Eq.~\eqref{eqn:dMN}. The arrows on the two $\psi$ segments both point to the insertion, as appropriate for a Majorana mass term.}
\label{fig:dMN}
\end{figure*}
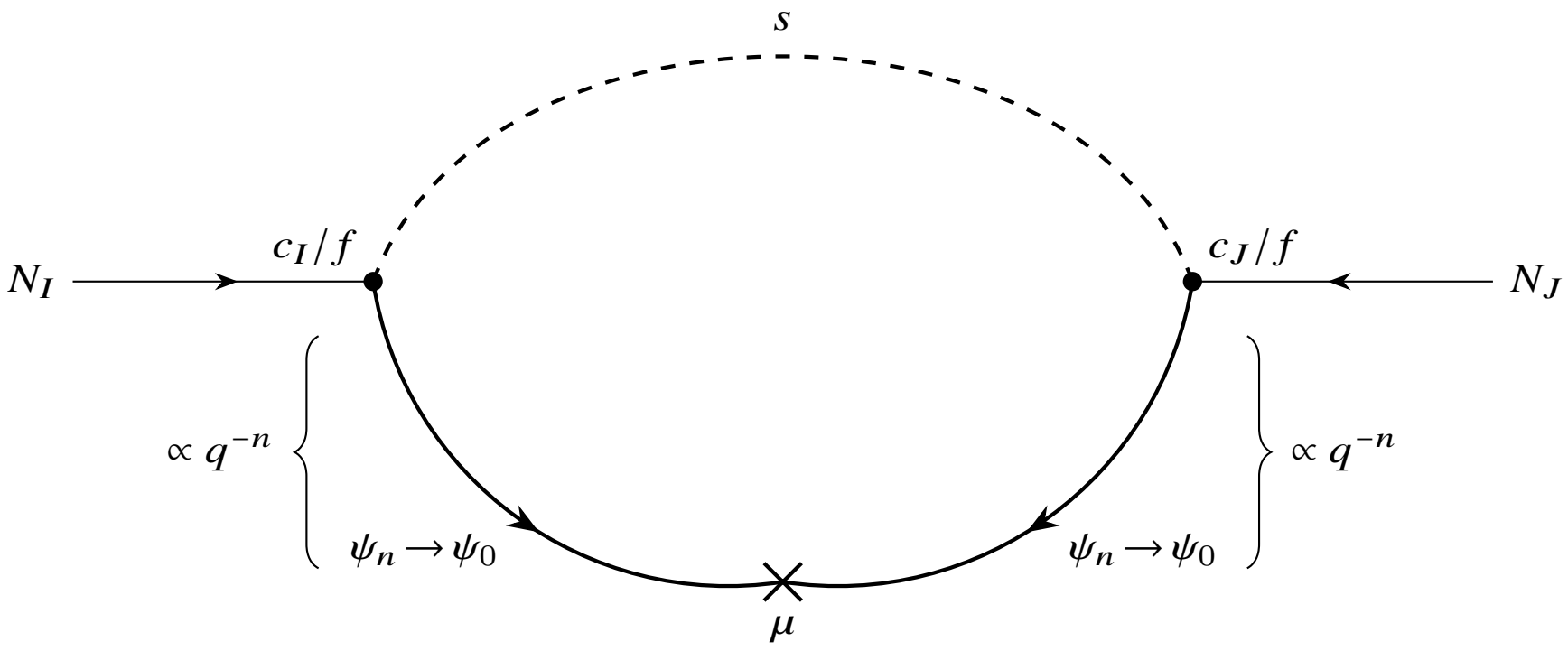

We checked Eq.~(\ref{eqn:app_eps}) by a numerical diagonalisation of the full mass matrix for $q=10$ and $m(q-1)=5\,M_\chi$. The ratio $\varepsilon_{\rm eff}/\varepsilon$ is $1.18$, $1.38$ and $2.05$ for $n=5$, $10$ and $22$ respectively, in agreement with the values $\mathrm{e}^{n\delta}=1.18$, $1.39$ and $2.05$ predicted by Eq.~(\ref{eqn:app_r}). For the reference chain $n=22$, the benchmark lifetime is thus reduced by a factor of about four, which can be absorbed in the coefficient $c$ at the level of an $\mathcal{O}(1)$ factor. By contrast, the correction becomes large when the lightest gear approaches the SHDM mass: the ratio reaches $1.3\times10^{2}$ for $m(q-1)=2\,M_\chi$ and $1.5\times10^{4}$ for $m(q-1)=1.5\,M_\chi$. The construction therefore requires $n\delta\lesssim 1$, that is
\begin{equation}
\label{eqn:app_cond}
m_1\gtrsim\sqrt{n}\,M_\chi,
\end{equation}
which is satisfied by the benchmark $m_1\simeq 5\,M_\chi$ for $n=22$. The mixing induced by $\mu$ remains, in this regime, a mild perturbation of the localisation exponent and does not spoil the clockwork suppression of the portal.

\section{Radiative stability of $M_N$}
\label{app:radiative}

The smallness of $M_N\lesssim10^{-10}~\mathrm{eV}$ must remain stable including quantum corrections. The two portal vertices and one insertion of $\mu$, the spurion that connects $\psi_n^\dagger$ to $\psi_n^\dagger$, generate a Majorana mass for $N$ at loop level through an $s$--$\psi_n$ loop. We assume that all sources of $U(1)_L$ breaking in the SHDM sector, $\mu$ and its partners, sit at the site $0$ of the chain. The insertion must then be carried along the chain twice, from the site $0$ to the site $n$ and back. Each crossing costs at most the zero-mode factor $q^{-n}$, and the gear contributions are expected to fall at least as fast. With derivative vertices, the loop is sensitive to the cutoff of the effective theory, $\Lambda_{\rm UV}\sim4\pi f$, at which the $1/f^2$ of the vertices is compensated, so that
\begin{equation}
\delta M_N\lesssim\frac{c^2}{16\pi^2}\,\mu\,q^{-2n}.
\label{eqn:dMN}
\end{equation}
In the mass basis, the contribution is smaller by a further factor $(m_g/f)^2\sim10^{-12}$ for $f=10^{16}~\mathrm{GeV}$. Requiring $\delta M_N\lesssim M_N\sim4\times10^{-11}~\mathrm{eV}$ with $\mu\simeq10^{9}~\mathrm{GeV}$ needs only $n\gtrsim14$ for $q=10$ ($n\gtrsim28$ for $q=3$), far below the chain length needed for the lifetime. For $q=10$ and $n=22$, one obtains $\delta M_N\lesssim10^{-28}~\mathrm{eV}$.

%\begin{table}[h]
%\centering
%\begin{tabular}{rcc}
%\toprule
%$n$ & $q=3$ & $q=10$ \\
%\midrule
%1 & 1.19 & 2.13 \\
%2 & 0.69 & 1.47 \\
%4 & 0.38 & 0.96 \\
%6 & 0.26 & 0.72 \\
%8 & 0.19 & --- \\
%\bottomrule
%\end{tabular}
%\caption{Ratio $\delta M_N\big/\big(\lambda^2\mu\,q^{-2n}/16\pi^2\big)$ computed numerically for the scalar loop. A ratio of order one or below confirms Eq.~\eqref{eqn:dMN} as an upper estimate.}
%\label{tab:dMN}
%\end{table}

%The scaling $q^{-2n}$ was checked numerically, by evaluating the same loop with the exact $(2n+1)\times(2n+1)$ fermion mass matrix, $\mu$ being placed at the site $0$, and a non-derivative coupling $\lambda$ to a scalar of mass $m_k$, which bounds the derivative case with $\lambda\to c$. The chirality-flipping propagator is $G_{nn}(p^2)=[\mathcal M(p^2+\mathcal M^2)^{-1}]_{\psi_n\psi_n}$ and
%\begin{equation}
%\delta M_N=\frac{\lambda^2}{16\pi^2}\int_0^\infty\!dp^2\,p^2\,G_{nn}(p^2)\,D_{kk}(p^2),
%\end{equation}
%where $D_{kk}$ is the scalar propagator. In units $m=m_k=1$, with $\mu$ chosen such that $M_\chi/m_g^{\rm min}\simeq0.2$, the exact result to the estimate of Eq.~\eqref{eqn:dMN} are given in Table~\ref{tab:dMN}. The coefficient is $\mathcal O(1)$ or smaller and decreases slowly with $n$, so that $q^{-2n}$ is the right scaling and a conservative bound. The ratio also decreases as $\mu$ approaches the gear threshold. The check is one-loop and keeps only the scalar integral, so that Dirac-structure and sign factors of order one are not tracked.

%%%%%%%%%%%%%%%%%%%%%%%%%%%%%%%%%%%%%%%%%%%%%%%%%%%%%%%%%
\section{Further properties of the scalar $s$}
\label{app:s}

\paragraph{Couplings.} Since non-derivative couplings are forbidden for $s$ by the shift symmetry, the only coupling of $s$ to the dark sector is the derivative portal of Eq.~\eqref{eqn:L_portal_deriv}, equivalent on shell to a Yukawa coupling proportional to the heavy mass, and the couplings to the SM are suppressed by $1/f^2$. The decay $h\to ss$ induced by $(\partial s)^2|H|^2/f^2$  has for instance a width $\Gamma\sim c_H^2v^2m_h^5/f^4$, which is negligible. Consequently, there is no invisible-Higgs-width or direct-detection constraint on $s$. Besides, since $s$ is $Z_2$-odd, couplings of the form $s\,F\tilde F$ are forbidden.

\begin{figure}[t]
\centering
% ---- (a) fermion loop with two Yukawa vertices
\begin{minipage}[b]{0.30\textwidth}
\centering
\begin{tikzpicture}[scale=0.9, every node/.style={font=\small}]
  \draw[dashed, thick] (-2.2,0) node[left] {$s$} -- (-0.8,0);
  \draw[dashed, thick] (2.2,0) node[right] {$s$} -- (0.8,0);
  \draw[->-=0.25, thick] (0,0) circle (0.8);
  \draw[->-=0.75, thick] (0,0) circle (0.8);
  \fill (-0.8,0) circle (2pt); \fill (0.8,0) circle (2pt);
  \node at (0,1.15) {$\psi$};
  \node at (0,-1.35) {$\propto (m_g/f)^2$};
\end{tikzpicture}

\small (a)
\end{minipage}
\hfill
% ---- (b) seagull contact term
\begin{minipage}[b]{0.30\textwidth}
\centering
\begin{tikzpicture}[scale=0.9, every node/.style={font=\small}]
  \draw[dashed, thick] (-1.6,-1.0) node[left] {$s$} -- (0,0);
  \draw[dashed, thick] (1.6,-1.0) node[right] {$s$} -- (0,0);
  \draw[->-=0.5, thick] (0,0.8) circle (0.8);
  \fill (0,0) circle (2.5pt);
  \node at (0,2.1) {$\psi$};
  \node at (0,-1.35) {$\propto m_g/f^2$};
\end{tikzpicture}

\small (b)
\end{minipage}
\caption{ One-loop contributions to the mass of $s$ from a heavy fermion of mass $m_g$ in the basis where the derivative portal has been traded for Yukawa couplings: the loop with two Yukawa vertices (a) and the contact term $s^2\bar\psi\psi$ (b). Their non-derivative parts cancel at zero external momentum, as required by the shift symmetry.}
\label{fig:s_diagrams}
\end{figure}
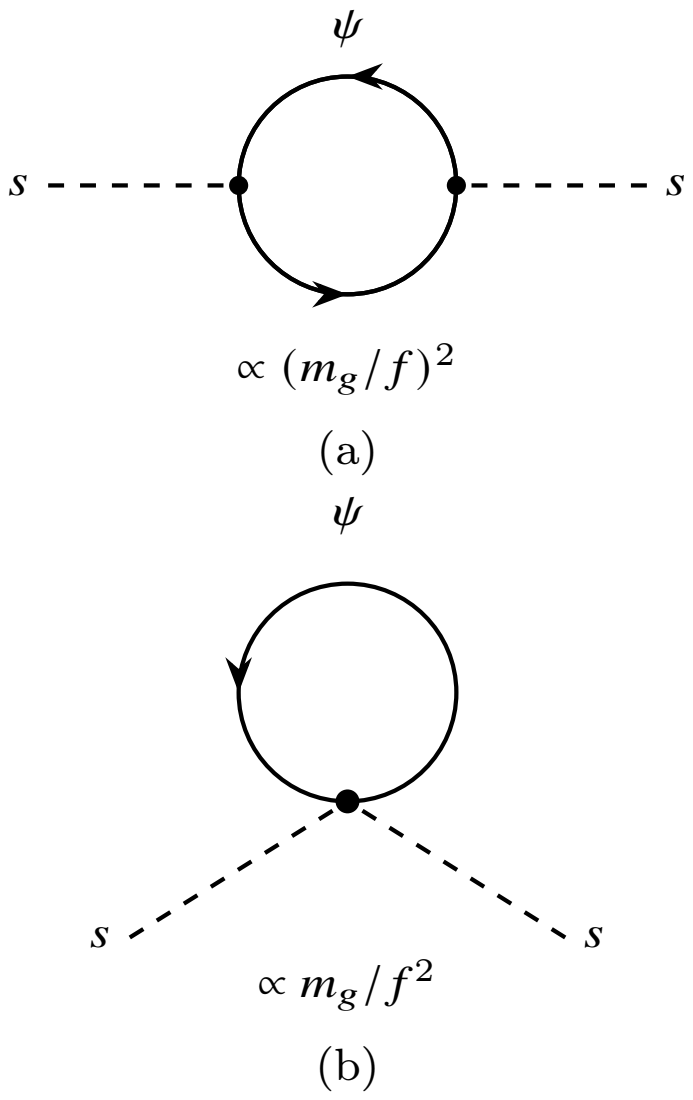

\paragraph{Protection of the mass of $s$.} The Lagrangian~\eqref{eqn:L_s} with the derivative portal~\eqref{eqn:L_portal_deriv} is invariant under $s\to s+a$ for any fermion masses, because the portal involves $\partial_\mu s$ only. Radiative corrections cannot therefore generate a mass term: the only mass is the explicit breaking $m_s^2$, which renormalises multiplicatively,
\begin{equation}
\frac{\delta m_s^2}{m_s^2}\sim\frac{c^2m_g^2}{16\pi^2f^2}\sim10^{-15}.
\end{equation}
The cancellation is illustrated in Figure~\ref{fig:s_diagrams}a,b: the one-loop correction of a non-derivative coupling, $\delta m_s^2\sim\lambda^2q^2m^2\ln(\Lambda^2/m_g^2)/4\pi^2$, does not apply here, since in the basis where the derivative is traded for Yukawa couplings, the contact terms $s^2\bar\psi\psi$ of panel (b) cancel it exactly at zero momentum. The mass $m_s$ itself is not explained and is a free parameter, natural in the technical sense that setting it to zero restores a symmetry. 
%The shift symmetry is also global, so that gravity-induced terms of the form $\bar M_{\rm Pl}^4\,e^{-S}\cos(s/f)$ must not exceed $\tfrac12m_s^2f^2\approx5\times10^{33}~\mathrm{GeV}^4$, that is, $\lesssim10^{-40}\,\bar M_{\rm Pl}^4$ for $f=10^{16}~\mathrm{GeV}$. This is an axion-quality-type requirement, much weaker than for a light axion since $m_s=10~\mathrm{GeV}$ is large.

%%%%%%%%%%%%%%%%%%%%%%%%%%%%%%%%%%%%%%%%%%%%%%%%%%%%%%%%%
\section{Further cosmological details}
\label{app:cosmo}

\paragraph{Inflaton width.} For $T_{\rm RH}\simeq0.5~\mathrm{GeV}$, the total width of the inflaton is $\Gamma_\phi\simeq2.7\times10^{-19}~\mathrm{GeV}$, since $T_{\rm RH}\simeq\big(90/\pi^2g_\star\big)^{1/4}\sqrt{\Gamma_\phi\bar M_{\rm Pl}}$ with $g_\star\simeq60$. The partial width into the SHDM is $\Gamma(\phi\to\chi\chi)=B\,\Gamma_\phi$, and the interaction of Eq.~\eqref{eqn:L_phi} gives $\Gamma(\phi\to\chi\chi)\simeq y_\phi^2\mathcal{N}_0^4M_\phi/16\pi$ with $\mathcal{N}_0^4\simeq1$. For $B\simeq2\times10^{-5}$ and $M_\phi=3\times10^{13}~\mathrm{GeV}$, this requires $y_\phi\sim3\times10^{-18}$, factors of order one being ignored. Since $B\propto M_\phi/T_{\rm RH}$, a lower $T_{\rm RH}$ brings $B$ closer to unity and thus reduces the tuning on this parameter.

\paragraph{Initial value of $s$.} Since $s$ is stable, any population created by its initial field value survives. During inflation $s$ is effectively massless, $m_s\ll H_{\rm inf}$, and takes a value $s_i$ in its field range $(-\pi f,\pi f)$. At low reheating temperature, $H_{\rm RH}=\Gamma_\phi\sim10^{-19}~\mathrm{GeV}\ll m_s$, so that the oscillations of $s$ start at $H=m_s$, well before reheating and while the energy density of the Universe is dominated by that of the inflaton. Both $s$ and the inflaton then redshift as matter, and $\rho_s/\rho_\phi$ stays constant until reheating, with
\begin{equation}
\frac{\rho_s}{\rho_\phi}\Big|_{H=m_s}=\frac{\tfrac12m_s^2s_i^2}{3m_s^2\bar M_{\rm Pl}^2}=\frac{s_i^2}{6\bar M_{\rm Pl}^2},
\end{equation}
where $\rho_\phi=3H^2\bar M_{\rm Pl}^2$ at the onset of oscillations. At reheating, $n_s=(\rho_s/\rho_\phi)\,\rho_{\rm RH}/m_s$, and dividing by the entropy density in the instantaneous-decay approximation gives
\begin{equation}
Y_s\simeq\frac34\frac{T_{\rm RH}}{m_s}\,\frac{s_i^2}{6\bar M_{\rm Pl}^2}.
\end{equation}
Requiring that $s$ does not overclose the Universe, $Y_s\lesssim4\times10^{-11}$ for $m_s=10~\mathrm{GeV}$ (the abundance of a $10~\mathrm{GeV}$ particle that would make up all the DM), gives $s_i\lesssim s_{\rm sat}\equiv2\times10^{14}~\mathrm{GeV}$, that is $\theta_i=s_i/f\lesssim2\times10^{-2}$ for $f=10^{16}~\mathrm{GeV}$. Saturating the bound would make $s$ a second dark-matter component.

\bibliographystyle{epjc} 
\bibliography{biblio}

\end{document}